\documentclass[11pt,a4paper]{article}
\ifdefined\pdfoutput\pdfoutput=1\fi
\ifdefined\pdfminorversion\pdfminorversion=7\fi
\newif\ifjournalstyle
\IfFileExists{jheppub.sty}{\journalstyletrue}{\journalstylefalse}
\ifjournalstyle
  \usepackage{jheppub}
\else
  \usepackage[margin=26mm]{geometry}
  \usepackage{amsmath,amssymb,graphicx}
  \usepackage[numbers,sort&compress]{natbib}
  \usepackage[colorlinks=true,citecolor=blue,linkcolor=blue,urlcolor=blue]{hyperref}
  \numberwithin{equation}{section}
  \date{}
\fi
\usepackage{booktabs,graphicx}
\graphicspath{{figures/}{../figures/}}
\newcommand{\paperfigure}[1]{\makebox[\linewidth][c]{\includegraphics{#1}}}
\newcommand{\W}{\mathcal{W}}
\newcommand{\Z}{\mathbb Z}
\newcommand{\RP}{\mathbb{RP}}
\newcommand{\HH}{\mathcal H}
\newcommand{\dd}{\mathrm d}
\newcommand{\ee}{\mathrm e}
\newcommand{\Tr}{\operatorname{Tr}}
\newcommand{\GB}{\lambda_{\rm GB}}
\newcommand{\scrm}{m_{\rm scr}}
\newcommand{\re}{\operatorname{Re}}
\newcommand{\im}{\operatorname{Im}}
\newcommand{\Ap}{\mathsf A_{\rm P}}
\newcommand{\As}{\mathsf A_{\rm S}}
\newcommand{\Ax}{\mathsf A_x}
\newcommand{\thh}{\theta_H}
\newcommand{\Srad}{\mathcal R}

\title{From Casimir energies to thermal screening on a non-orientable quotient of Schwarzschild--AdS\textsubscript{5}}
\ifjournalstyle
  \author[a]{Natthason Autthisin,}
  \author[a]{Pongsapol Khumma,}
  \author[b,c]{Phongpichit Channuie}
  \author[a]{and~Daris~Samart}
\affiliation[a]{Khon Kaen Particle Physics and Cosmology Theory Group (KKPaCT), Department of Physics, Faculty of Science, Khon Kaen University,\\ Khon Kaen 40002, Thailand}
\affiliation[b]{School of Science, Walailak University, Nakhon Si Thammarat, 80160, Thailand}
\affiliation[c]{College of Graduate Studies, Walailak University, Nakhon Si Thammarat, 80160, Thailand}
\emailAdd{natthasorn\_ut@kkumail.com}
\emailAdd{pongsapol.k@kkumail.com}
\emailAdd{phongpichit.ch@mail.wu.ac.th}
\emailAdd{darisa@kku.ac.th}
\else
  \author{Natthason Autthisin$^a$, Pongsapol Khumma$^a$,\\
    Phongpichit Channuie$^{b,c}$ and Daris Samart$^a$}
\fi
\hypersetup{pdftitle={From Casimir energies to thermal screening on a non-orientable quotient of Schwarzschild-AdS5},
pdfauthor={Natthason Autthisin, Pongsapol Khumma, Phongpichit Channuie, Daris Samart}}

\long\def\paperabstract{We investigate the one-loop effect of a topological identification on quantum fields in a black hole spacetime. The background is the non-orientable quotient of the five-dimensional Schwarzschild--AdS black hole, obtained by a reflection of the Kruskal section combined with the antipodal map on \(S^3\). On this background a real scalar and a real pseudoscalar of equal mass \(m\) obey the same local field equation. However, their one-loop partition functions \(Z_+\) and \(Z_-\), i.e., the Gaussian path integrals over the fluctuations of the probe fields on the fixed background, are different. We define the observable \(\W_\nu\equiv\log(Z_+/Z_-)\), where \(\nu=\sqrt{4+m^2L^2}\geq1\) and \(L\) is the AdS radius. It is the difference of the one-loop effective actions of the two fields, it is free of ultraviolet divergences, and \(\pm\W_\nu/2\) is the contribution of the identification to \(\log Z_\pm\). We show that only the static modes contribute to \(\W_\nu\), which is positive and decreases with the horizon radius \(r_h\). For a small black hole, \(r_h\ll L\), we obtain \(\W_\nu=\frac{1}{16}\log(L/r_h)+C(\nu)+o(1)\). The difference of the Casimir energies on \(\RP^3\) fixes the logarithmic term. We determine \(C(\nu)\) by matching the radial solutions and evaluate \(C(2)\) in closed form. For a large black hole, \(r_h\gg L\), \(\W_\nu\) is exponentially small. The suppression is governed by the scalar screening mass and the antipodal distance \(\pi L\) on the boundary sphere, and we calculate the first three relative corrections for a massless field. In the dual field theory \(\exp(\W_\nu)\) is a ratio of amplitudes between crosscap states. We discuss its consequences for the two black holes at the same Hawking temperature.}
\def\paperkeywords{Black Holes, AdS-CFT Correspondence, Thermal Field Theory}
\ifjournalstyle
 \abstract{\paperabstract}
\fi
\begin{document}
\maketitle
\ifjournalstyle\else
 \begin{center}\small
 $^{a}$Khon Kaen Particle Physics and Cosmology Theory Group (KKPaCT), Department of Physics, Faculty of Science, Khon Kaen University,\\ Khon Kaen 40002, Thailand\\
 $^{b}$School of Science, Walailak University, Nakhon Si Thammarat, 80160, Thailand\\
 $^{c}$College of Graduate Studies, Walailak University, Nakhon Si Thammarat, 80160, Thailand\\
 \texttt{natthasorn\_ut@kkumail.com}\\
 \texttt{pongsapol.k@kkumail.com}\\
 \texttt{phongpichit.ch@mail.wu.ac.th}\\
 \texttt{darisa@kku.ac.th}
 \end{center}
 \begin{abstract}\paperabstract\end{abstract}
 \clearpage\tableofcontents\bigskip
\fi
\raggedbottom

\section{Introduction}

The thermal properties of a black hole are determined by local data at the horizon. For instance, the Hawking temperature follows from the regularity of the Euclidean metric. However, the quantum properties of a matter field also depend on the global structure of spacetime. A well-known example is obtained by identifying the two exterior regions of the extended Schwarzschild solution by a reflection combined with the antipodal map. This gives a black hole with a single exterior~\cite{lm98}, whose exterior metric is the same as that of the Schwarzschild black hole. Nevertheless, a particle detector can distinguish the two spacetimes~\cite{sm,ng}. In the framework of the AdS/CFT correspondence, this identification has been investigated through the boundary state~\cite{lm99,r1} and its correlation functions~\cite{r4,r5}. In higher dimensions, the orientability of the quotient depends on the action of the identification on the horizon~\cite{r2,r3}.

Non-orientable quotients of this type are relevant for the gravitational path integral. In quantum gravity the spacetime inversions are expected to be gauge symmetries. Their gauging is implemented by the sum over topologies, which includes non-orientable geometries~\cite{hn}. The dual field theory is then defined on a non-orientable manifold~\cite{r7,gkz,cr}. At the classical level the effect of a free identification is simple, since the on-shell action of the quotient is one half of that of its cover. The first contribution that depends on the identification in a nontrivial way is the one-loop contribution of the fluctuations around the classical solution. For the non-orientable quotient of the Ba\~nados--Teitelboim--Zanelli (BTZ) black hole, whose conformal boundary is a Klein bottle, Maloney and Ross~\cite{r7} calculated the one-loop correction and found an additional contribution depending on the modulus of the Klein bottle (see also ref.~\cite{r6} for the non-orientable spacetime of the eternal BTZ black hole). Their result relies on the fact that the BTZ black hole is locally AdS\(_3\), so that the one-loop determinant follows from a sum over images. In five dimensions, the Schwarzschild--AdS geometry is no longer locally AdS and the image sum on hyperbolic space does not apply directly. Moreover, two black holes of different radii can have the same Hawking temperature. To the best of our knowledge, the one-loop effect of the identification has not been calculated for such a black hole.

In this work, we investigate how the identification affects a quantum field on the non-orientable quotient of the five-dimensional Schwarzschild--AdS black hole. We consider a free real field \(\Phi_\sigma\) of mass \(m\) as a probe on the fixed background. On a non-orientable manifold such a field is either a scalar, \(\sigma=+1\), or a pseudoscalar, \(\sigma=-1\). The two fields obey the same local field equation. Upon transport around the noncontractible loop, however, only the pseudoscalar changes sign. The partition function of each field is the Gaussian path integral
\begin{equation}
 Z_\sigma=\int{\cal D}\Phi_\sigma\,\ee^{-I_\sigma[\Phi_\sigma]}
 =\left[\det\left(-\nabla^2+m^2\right)_\sigma\right]^{-1/2},
 \label{zdef}
\end{equation}
where \(I_\sigma\) is the Euclidean action of the free field and the determinant is the functional determinant of the Klein--Gordon operator acting on the fields of parity \(\sigma\). It is worth specifying the meaning of the one-loop contribution in this work. In the semiclassical expansion of the gravitational path integral, the classical action of the black hole is of order \(L^3/G_5\), where \(G_5\) is the five-dimensional Newton constant, whereas \(\log Z_\sigma\) is of order \(G_5^0\). It corresponds to a single closed loop of the field \(\Phi_\sigma\) on the classical background and includes neither self-interactions of the field nor fluctuations of the metric. Functional determinants of this type have been studied on AdS black holes by means of quasinormal modes~\cite{r9,r10} and radial connection coefficients~\cite{r11}. The latter also enter thermal correlation functions~\cite{r12}.

The observable calculated in this work is the logarithm of the ratio of the two partition functions,
\begin{equation}
 \W_\nu(x)\equiv\log\frac{Z_+}{Z_-},\qquad x=\frac{r_h}{L},\qquad
 \nu=\sqrt{4+m^2L^2},
 \label{obs}
\end{equation}
where \(r_h\) and \(L\) are the horizon and AdS radii, respectively. We use standard quantization with \(\nu\geq1\) and write \(\W=\W_2\) for the massless field. The meaning of \(\W_\nu\) is as follows. Since \(-\log Z_\sigma\) is the one-loop effective action of the field, \(\W_\nu\) is the difference of the effective actions of the pseudoscalar and the scalar. As shown in section~\ref{formalism}, the product \(Z_+Z_-\) is the partition function \(Z_{\rm cov}\) of one field on the orientable cover, so that \(\log Z_\sigma=\frac12\log Z_{\rm cov}+\sigma\W_\nu/2\) (see eq.~\eqref{pair}). The first term is one half of the result on the two-sided black hole and contains all ultraviolet divergences. The second term is the contribution of the identification. It is finite and does not depend on the regularization. Therefore \(\W_\nu\) isolates the one-loop effect of the non-orientable identification, in the same way as the additional contribution of ref.~\cite{r7} for the BTZ black hole. Note that \(\W_\nu\) is not a generating functional of correlation functions. It is evaluated at vanishing source for the operator dual to \(\Phi_\sigma\) and is a function of \(x\) and \(\nu\) only. In a given theory the parity of each field is fixed, and the ratio in eq.~\eqref{obs} isolates the image contribution of a single field. In the dual field theory \(\exp(\W_\nu)\) is the ratio of two amplitudes between crosscap states, which differ in the parity assigned to the operator dual to the field (section~\ref{physics}).

Our main results are as follows. First, we show that the contributions of all nonzero Euclidean frequencies cancel in eq.~\eqref{obs}. The observable is given by a sum over the static radial spectrum, eq.~\eqref{master}. It is positive, i.e., \(Z_+>Z_-\), and decreases monotonically with the horizon radius and with the mass. Second, for a small black hole we obtain
\begin{equation}
 \W_\nu(x)=\frac1{16}\log\frac1x+C(\nu)+o(1),\qquad x\ll1 .
 \label{introsmall}
\end{equation}
The coefficient \(1/16\) is the difference of the Casimir energies of the two fields on \(\RP^3\)~\cite{dowker,r8}. The constant \(C(\nu)\) follows from matching the near-horizon and AdS solutions, and for the massless field it is evaluated in closed form. Third, for a large black hole the observable is exponentially small,
\begin{equation}
 \W(x)\simeq c^2x^2\ee^{-\pi cx},\qquad x\gg1,\qquad c=3.4041,
 \label{introlarge}
\end{equation}
where \(c\) is the lowest scalar screening mass in units of \(\pi T_H\)~\cite{r13,r14} and \(T_H\) is the Hawking temperature. We calculate the first three corrections in powers of \(1/x\), which are due to the curvature of the boundary sphere. Both limits are verified numerically, and the numerical results cover the intermediate radii.

These results have the following physical consequences. The non-orientability of the quotient does not appear in the classical action beyond the factor \(1/2\). However, it distinguishes fields of opposite parity at one loop. For the small black hole the effect grows logarithmically, since the region \(r_h\ll r\ll L\) acts as a long cylinder with spatial section \(\RP^3\). For the large black hole the effect is screened over the antipodal distance on the boundary sphere, and \(Z_\sigma\) approaches \(Z_{\rm cov}^{1/2}\) up to exponentially small terms. At the same Hawking temperature the small black hole therefore carries a much larger one-loop effect. For a finite number of fields, however, this does not compensate its larger classical action.

Throughout this work the field is a probe on a given black hole background of five-dimensional Einstein gravity. We do not include metric fluctuations and we do not determine which saddle dominates the gravitational path integral. In the planar limit the lightest metric channel has a smaller screening mass than the scalar~\cite{r14}. If this channel survives the projection, the scalar contribution is subleading for a large black hole. We return to these points in sections~\ref{physics} and~\ref{end}.

This paper is organized as follows. In section~\ref{formalism} we describe the non-orientable quotient, define the partition functions of the two fields and reduce the observable to a sum over the static radial spectrum. Section~\ref{small} is devoted to the small black hole, where we derive the logarithmic term and the finite constant. In section~\ref{large} we consider the large black hole and obtain the exponential suppression together with its corrections. The numerical results at intermediate radii and the tests of the two limits are presented in section~\ref{num}. In section~\ref{physics} we discuss the interpretation in the dual field theory and the consequences for the two black holes at fixed temperature and at fixed energy. Our conclusions and an outlook are given in section~\ref{end}. Appendix~\ref{smallapp} contains the technical details of the small-radius expansion, appendix~\ref{spectralapp} the spectral and numerical methods together with the comparison with the BTZ black hole, and appendix~\ref{gb} the first-order response to a Gauss--Bonnet coupling.

\section{The non-orientable quotient and the observable}\label{formalism}

In this section we set up the calculation. We first describe the black hole and its non-orientable quotient. We then define the partition functions of the two fields and the observable \(\W_\nu\). Finally, we show that \(\W_\nu\) reduces to a sum over the static radial spectrum, which is the starting point of sections~\ref{small} and~\ref{large}.

\subsection{Black hole geometry and the identification}

In five-dimensional Einstein gravity with \(\Lambda=-6/L^2\) and signature \((-++++)\), the Schwarzschild--AdS metric and the Hawking temperature are given by
\begin{align}
 \dd s^2&=-f(r)\dd t^2+\frac{\dd r^2}{f(r)}+r^2\dd\Omega_3^2,\qquad
 f(r)=1+\frac{r^2}{L^2}-\frac{\mu}{r^2},\label{metric}\\
 \mu&=r_h^2(1+x^2),\qquad
 T_H=\left.\frac{1}{4\pi}\frac{\dd f}{\dd r}\right|_{r_h}
 =\frac{1+2x^2}{2\pi r_h} .\label{TH}
\end{align}
Here \(\dd\Omega_3^2\) is the metric on the unit three-sphere. With \(\thh=\pi T_H L\), eq.~\eqref{TH} gives two branches for \(T_H>T_{\min}\),
\begin{equation}
 x_\pm=\frac{\thh\pm\sqrt{\thh^2-2}}{2},\qquad
 x_-x_+=\frac12,\qquad T_{\min}=\frac{\sqrt2}{\pi L}.
 \label{branches}
\end{equation}
We use \(x_-\) and \(x_+\) for the small and large black holes, respectively. These labels should not be confused with the subscript of \(Z_\sigma\), which denotes the parity of the field.

We now define the identification on the maximally extended spacetime. In the right exterior we introduce \(U=-\exp[-\kappa(t-r_*)]\) and \(V=\exp[\kappa(t+r_*)]\), where \(\dd r_*/\dd r=1/f\) and \(\kappa=2\pi T_H\). The extended metric is invariant under
\begin{equation}
 J(U,V,p)=(V,U,-p),\qquad p\in S^3 .
 \label{involution}
\end{equation}
The map \(J\) preserves the Kruskal time \((U+V)/2\) and reverses the spatial coordinate \((V-U)/2\). It interchanges the two exterior regions, so that the quotient by \(J\) has a single exterior. The antipodal map on \(S^3\) acts freely and has degree \(+1\), i.e., it preserves the orientation of \(S^3\), whereas the reflection of the Kruskal section reverses the orientation. Hence the quotient is non-orientable, although it admits a global time orientation. For an \(S^2\) horizon the degree is \(-1\) and the corresponding quotient is orientable.

\begin{figure}[!htb]\centering
\paperfigure{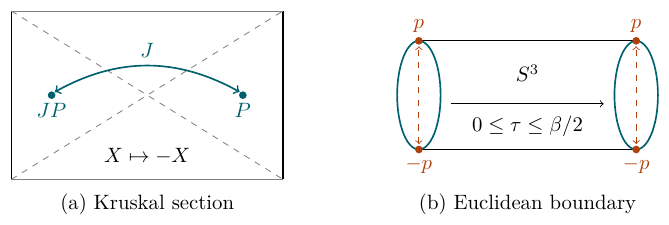}
\caption{(a) In the schematic Kruskal section \(J\) interchanges the exteriors, reverses \(X\) and sends \(p\) to \(-p\). The dashed lines denote the horizons. (b) The endpoints \(\tau=0,\beta/2\) each carry an antipodal identification on \(S^3\).}\label{fig:geometry}
\end{figure}

In the Euclidean section, choosing the origin of Euclidean time such that \(J(\tau,p)=(-\tau,-p)\), with \(\tau\sim\tau+\beta\) and \(\beta=1/T_H\), we obtain the bulk \(M\) and its conformal boundary \(Y\),
\begin{equation}
 M=(D^2\times S^3)/\Z_2,\qquad
 Y=(S^1_\beta\times S^3)/\Z_2\simeq\RP^4\#\RP^4 .
 \label{spaces}
\end{equation}
Cutting the cylinder in figure~\ref{fig:geometry} at its midpoint gives two copies of \(\RP^4\) with an open ball removed. Each of them is a crosscap, so that \(Y\) consists of two crosscaps separated by the Euclidean time \(\beta/2\) (see section~\ref{boundarysec}). Contracting the disk to its centre commutes with \(J\), so \(M\) retracts to \(\RP^3\). Both generators of \(\pi_1(Y)=\Z_2*\Z_2\) map to the generator of \(\pi_1(M)=\Z_2\). Accordingly, only the signs \((+,+)\) and \((-,-)\) at the two crosscaps extend into \(M\). Both give periodic fields around the full thermal circle.

For completeness, we comment on the spin structures. Since \(\RP^3\simeq SO(3)\) is parallelizable and the two normal directions have opposite parities, \(TM|_{\RP^3}\simeq\underline{\mathbb R}^{\,4}\oplus\gamma\), where \(\gamma\) is the tautological line. Thus \(w_2=0\) and \(w_1^2=w_1(\gamma)^2\ne0\). The quotient admits two \(\mathrm{Pin}^+\) structures and no \(\mathrm{Pin}^-\) structure~\cite{pin}. Neither scalar sector requires a choice of fermionic lift.

\subsection{One-loop partition functions and the observable}\label{obsdef}

We now define the observable. For a minimally coupled real field of mass \(m\), the Euclidean action reads
\begin{equation}
 I_\sigma=\frac12\int_M\dd^5x\,\sqrt{g}\,
 \left[g^{MN}\partial_M\Phi_\sigma\partial_N\Phi_\sigma
       +m^2\Phi_\sigma^2\right],\qquad
 \Phi_\sigma(JP)=\sigma\Phi_\sigma(P),\quad \sigma=\pm1 .
 \label{action}
\end{equation}
The orientation line is the only nontrivial real line bundle on \(M\). Its sections have \(\sigma=-1\), whereas an ordinary scalar has \(\sigma=+1\). The action density is well defined in both cases. We impose regularity at the horizon and vanishing source at the AdS boundary, where \(\Delta_\Phi=2+\nu\) is the dimension of the dual operator. The partition function \(Z_\sigma\) in eq.~\eqref{zdef} is the Gaussian integral over \(\Phi_\sigma\) with these boundary conditions. A real field on the orientable cover decomposes into its even and odd parts under \(J\). With compatible Gaussian measures, this decomposition gives
\begin{equation}
 Z_+Z_-=Z_{\rm cov},\qquad
 \log Z_\sigma=\frac12\log Z_{\rm cov}+\frac{\sigma}{2}\W_\nu .
 \label{pair}
\end{equation}
Here \(Z_{\rm cov}\) is the partition function of one real field on the two-sided black hole. The first term of \(\log Z_\sigma\) is therefore one half of the result on the cover, in the same way as the classical action. The second term is due to the identification, and we refer to it as the image contribution. Thus a field of parity \(\sigma\) receives the image contribution \(\sigma\W_\nu/2\), and the observable \(\W_\nu=\log Z_+-\log Z_-\) in eq.~\eqref{obs} isolates it. The image contributions cancel for equal multiplicities of the two parities. Alternatively, \(Z_\pm\) describe a scalar coupled to either of the two fixed flat \(\Z_2\) backgrounds~\cite{r2}.

To evaluate \(\W_\nu\) we introduce a common Dirichlet wall at \(r=r_{\rm w}\), which is removed at the end. For the Klein--Gordon operator \(P_m=-\nabla^2+m^2\) on the cover, the projectors \((1+\sigma J)/2\), with \(J\Phi(P)=\Phi(JP)\), define the restrictions \(P_{m,\sigma}\) to the fields of parity \(\sigma\). The real Gaussian integral in eq.~\eqref{zdef} yields
\begin{align}
 \W_\nu(x)&=\lim_{r_{\rm w}\to\infty}\W_{\nu,{\rm w}},\qquad
 \W_{\nu,{\rm w}}=\frac12\log\frac{\det P_{m,-}}{\det P_{m,+}},\notag\\
 \W_{\nu,{\rm w}}&=-\frac12\Tr(J\log P_m)
 =\frac12\int_0^\infty\frac{\dd\vartheta}{\vartheta}\,
       \Tr(J\ee^{-\vartheta P_m}).\label{heat}
\end{align}
The first line shows that \(\W_\nu\) is one half of the logarithm of the ratio of the two functional determinants. For this reason we also refer to \(\W_\nu\) as the relative determinant. In the second line the operator \(J\) is inserted into the heat trace on the cover. Every path from \(P\) to \(JP\) has length at least \(\pi r_h\). The inserted heat kernel is therefore exponentially small as \(\vartheta\to0\), including at the wall. As a result, all local ultraviolet terms cancel for a common measure and counterterms~\cite{r15}, and \(\W_\nu\) requires no renormalization.

\subsection{Reduction to the static spectrum}\label{staticsec}

The evaluation of eq.~\eqref{heat} simplifies in two steps. First, in order to separate the angular variables, consider \(P_\alpha=(r/L)^{2\alpha}P_m\) with density \((r/L)^{-2\alpha}\sqrt g\), \(0\leq\alpha\leq1\). At finite wall radius Duhamel's formula gives
\begin{equation}
 \partial_\alpha\Tr(J\ee^{-\vartheta P_\alpha})
 =2\vartheta\partial_\vartheta\Tr[J\log(r/L)\ee^{-\vartheta P_\alpha}] .
\end{equation}
The transformation to a fixed measure commutes with \(J\) and contributes only a commutator to the trace. The integrated derivative vanishes at small proper time by the separation of the images and at large proper time by positivity, proved below. The rescaling is bounded above and below at finite wall radius. A constant rescaling drops out in the same way. We may therefore replace \(P_m\) by \(r^2P_m\) in the relative determinant before removing the wall.

Second, the nonzero Euclidean frequencies cancel. For each \(k>0\), \(\cos(2\pi k\tau/\beta)\) and \(\sin(2\pi k\tau/\beta)\) obey the same radial equation and have opposite reflection parities. Their contributions to eq.~\eqref{heat} cancel at every \(\vartheta\). Only the static operator remains,
\begin{equation}
 r^2P_m\big|_{k=0}=\Ax^{(\nu)}-\nabla^2_{S^3},\qquad
 \Ax^{(\nu)}=-\frac1r\partial_r(r^3f\partial_r)+m^2r^2 .
 \label{static}
\end{equation}
The cancellation follows whenever \(J\) exchanges the frequency subspaces \(k\) and \(-k\) and the operator and its domain are invariant under time translations and the lift of the reflection. For gauge fields and gravity, the static projection also involves the tensor indices, constraints and ghosts.

By introducing \(u=r_h^2/r^2\) and \(b=x^2\), the eigenvalue equation following from eq.~\eqref{static} becomes
\begin{align}
 -4u^2\partial_u(f\partial_u\phi_j)+\frac{b(\nu^2-4)}{u}\phi_j
 &=\lambda_j\phi_j,\qquad f=(1-u)+b(1/u-u),\label{radial}\\
 \int_0^1\frac{\dd u}{u^2}\phi_i^*\phi_j&=\delta_{ij},\qquad
 a_j^2=\lambda_j-1,\qquad j=0,1,\ldots .
\end{align}
At \(u=1\) regularity excludes the logarithmic solution and implies \(f\partial_u\phi_j\to0\). At \(u=0\) we require \(\phi_j\propto u^{1+\nu/2}\). The measure \(\dd u/u^2\) follows from \(r\,\dd r\) up to normalization.

We now perform the angular sum. The angular harmonics of degree \(n-1\) have eigenvalue \(n^2-1\), degeneracy \(n^2\) and parity \((-1)^{n-1}\). Defining
\begin{equation}
 K(\vartheta)=\sum_{n=1}^\infty(-1)^{n-1}n^2\ee^{-n^2\vartheta},
 \qquad
 F(a)=\frac12\int_0^\infty\frac{\dd\vartheta}{\vartheta}
               \ee^{-a^2\vartheta}K(\vartheta),
 \label{angular}
\end{equation}
we have \(2K=\partial_\vartheta\sum_{n\in\Z}(-1)^n\ee^{-n^2\vartheta}\). Integration by parts gives
\begin{equation}
 F'(a)=-\frac{a^3}{2}\sum_{n\in\Z}\frac{(-1)^n}{n^2+a^2}
       =-\frac{\pi a^2}{2\sinh(\pi a)} .
\end{equation}
Poisson summation removes the lower endpoint. Using \(F(\infty)=0\) and expanding \(1/\sinh(\pi\xi)\), we obtain
\begin{align}
 \W_\nu(x)&=\sum_{j=0}^\infty F(a_j),\qquad
 F(a)=\frac{\pi}{2}\int_a^\infty\frac{\xi^2\,\dd\xi}{\sinh(\pi\xi)},\label{master}\\
 \W_\nu(x)&=\sum_{j=0}^\infty\sum_{\substack{l\geq1\\ l\ {\rm odd}}}
 \ee^{-\pi l a_j}\left(\frac{a_j^2}{l}+\frac{2a_j}{\pi l^2}
                 +\frac{2}{\pi^2l^3}\right).\label{odd}
\end{align}
Equation~\eqref{master} is the first main result of this work. The observable is determined by the static radial spectrum alone. Each radial eigenvalue gives a relative determinant on \(\RP^3\). In eq.~\eqref{odd} the integer \(l\) counts the windings around the noncontractible cycle of \(\RP^3\). The difference of the two characters selects odd windings and every term is positive. Hence \(Z_+>Z_-\) for all radii and masses, i.e., the identification enhances the scalar relative to the pseudoscalar.

The following bounds on the static spectrum are used below. Write \(\Ax^{(\nu)}=\As+b\Ap^{(\nu)}\), with \(\As\) and \(\Ap^{(\nu)}\) the coefficients of \(1\) and \(b\) in eq.~\eqref{radial}. For \(\phi=\sqrt u\,\psi\),
\begin{equation}
 4\int_0^1(1-u)|\partial_u\phi|^2\dd u
 =\int_0^1(1+u)|\phi|^2\frac{\dd u}{u^2}
 +4\int_0^1 u(1-u)|\partial_u\psi|^2\dd u .
 \label{hardy}
\end{equation}
Thus \(\As\geq1\). Replacing \(1/u-u\) in \(\Ap^{(\nu)}\) by \((1-u)/u\) gives a lower operator which maps \(u^p\) to
\begin{equation}
 4p(p-1)u^p+\big[\nu^2-4(p-1)^2\big]u^{p-1}.
\end{equation}
For \(p=p_0+j\), \(p_0=1+\nu/2\), the second term vanishes at \(j=0\). Orthogonalizing these powers gives a complete eigenbasis with eigenvalues \(4p(p-1)\). The min--max principle yields
\begin{equation}
 a_j^2\geq 4x^2(j+p_0)(j+p_0-1)>0 .
 \label{bound}
\end{equation}
Appendix~\ref{wall} shows that the form domain is independent of \(b>0\) and \(\nu\geq1\) and that the wall eigenvalues decrease to their limiting values. Equations~\eqref{odd} and~\eqref{bound} then justify removal of the wall by dominated convergence.

Finally, increasing \(b\) adds a positive multiple of \(\Ap^{(\nu)}\), while increasing \(m^2L^2\) adds a positive multiple of \(b/u\). Since \(F'<0\), \(\W_\nu\) decreases with either \(r_h/L\) or \(m^2L^2\) at fixed value of the other parameter. In the next two sections we determine the behaviour of this monotonic function for small and large black holes.

\section{Small black holes and the Casimir energy}\label{small}

We first consider the small black hole, \(x\ll1\). In this limit the static spectrum becomes dense and \(\W_\nu\) grows without bound. The purpose of this section is to derive the small-radius law in eq.~\eqref{introsmall}. We proceed in three steps. In section~\ref{logsec} we identify the origin of the logarithm. Section~\ref{contoursec} provides a contour representation of \(\W_\nu\) in terms of the radial solutions. In section~\ref{matchsec} we use it to determine the constant \(C(\nu)\) by matching the near-horizon and AdS solutions.

\subsection{The logarithmic contribution}\label{logsec}

For \(r_h\ll r\ll L\), both the mass term of the black hole and the cosmological term in \(f\) are small. Putting \(s=\log(r/r_h)\), \(B=\log(L/r_h)\) and \(\Psi=r\phi\), we have \(r|\phi|^2\dd r=|\Psi|^2\dd s\). Equation~\eqref{radial} becomes
\begin{align}
 \left[-\partial_s f\partial_s+V_\nu(s)\right]\Psi&=a^2\Psi,\notag\\
 f&=1+\ee^{2(s-B)}-(1+x^2)\ee^{-2s},\notag\\
 V_\nu&=f+\partial_s f-1+(\nu^2-4)\ee^{2(s-B)}
       =(\nu^2-1)\ee^{2(s-B)}+(1+x^2)\ee^{-2s}.
 \label{throat}
\end{align}
For \(s\gg1\) and \(B-s\gg1\), the full static operator reduces to \(-\partial_s^2-\nabla^2_{S^3}+1\). The term \(+1\) follows from the radial transformation and coincides with the conformal coupling on the unit three-sphere. Thus, in the intermediate region, a minimally coupled five-dimensional field gives the conformal scalar operator on a cylinder of length \(B\) with spatial section \(\RP^3\).

The frequencies \(n\) have degeneracy \(n^2\). Odd \(n\) contribute to the scalar and even \(n\) to the pseudoscalar. The corresponding Casimir energies for evolution along \(s\) are
\begin{equation}
 E_+=\frac12(1-2^3)\zeta(-3)=-\frac7{240},\qquad
 E_-=\frac12\,2^3\zeta(-3)=\frac1{30}.
\end{equation}
Since the evolution along the cylinder contributes \(-BE_\sigma\) to \(\log Z_\sigma\), the difference gives \(\W_\nu\simeq B(E_--E_+)=B/16\). Equivalently, the leading radial density (appendix~\ref{uniform}) \(B/\pi\) in eq.~\eqref{master} gives
\begin{equation}
 \lim_{B\to\infty}\frac{\W_\nu}{B}
 =\frac1\pi\int_0^\infty F(a)\dd a
 =\frac12\int_0^\infty\frac{\xi^3\dd\xi}{\sinh(\pi\xi)}
 =\frac6{\pi^4}\sum_{\substack{l\geq1\\l\ {\rm odd}}}l^{-4}
 =\frac1{16}.
 \label{density}
\end{equation}
Therefore, the logarithm is due to the increasing length of the intermediate region, in which the two fields have different Casimir energies. It is an infrared effect. For every \(x>0\), the ultraviolet limit of the inserted heat trace still vanishes.

\subsection{Radial determinant at complex angular momentum}\label{contoursec}

The Casimir energies fix the coefficient of \(B\) but not the finite term, which depends on both ends of the intermediate region. To calculate it we need a representation of \(\W_\nu\) in terms of the radial solutions rather than the eigenvalues. For this purpose we analytically continue \(n\) to \(q\) with \(\re q>0\). The solution regular at the horizon satisfies
\begin{equation}
 \partial_r(r^3 f\partial_r Y_q)
   =(q^2-1+m^2r^2)rY_q,\qquad Y_q(r_h)=1 .
 \label{source}
\end{equation}
We define \(G_\nu(q)=\lim_{r\to\infty}(r/L)^{2-\nu}Y_q(r)\) and the normalized quantity \(\widehat G_\nu(q)=G_\nu(q)/G_\nu(1)\). For \(m=0\), \(Y_1=1\). At the wall we choose a second solution with \(Y_{\rm w}(r_{\rm w})=0\) and \(r_{\rm w}^3f(r_{\rm w})\partial_rY_{\rm w}(r_{\rm w})=-1\). The weighted Wronskian of this solution with \(Y_q\) is \(Y_q(r_{\rm w})\). Differentiating eq.~\eqref{source} with respect to \(q^2\) and integrating against \(Y_{\rm w}\) gives the radial Green function trace~\cite{km,r16,r11},
\begin{align}
 \partial_{q^2}\log Y_q(r_{\rm w})
 &=\int_{r_h}^{r_{\rm w}}\frac{rY_qY_{\rm w}}{Y_q(r_{\rm w})}\dd r
   =\sum_j\frac1{a_j(r_{\rm w})^2+q^2},\notag\\
 \log\widehat G_\nu(q)&=\sum_{j=0}^\infty
      \log\frac{a_j^2+q^2}{a_j^2+1} .
 \label{product}
\end{align}
In the second line we integrate from \(q=1\) and remove the wall using eq.~\eqref{bound}. The product converges locally uniformly for \(\re q>0\).

\begin{figure}[tb]\centering
\paperfigure{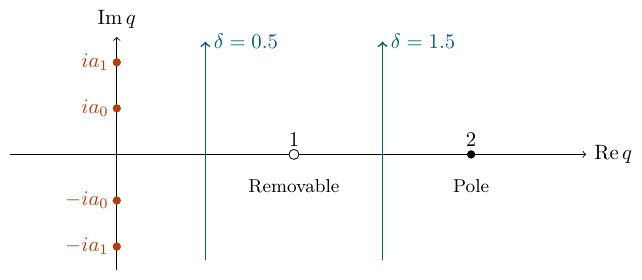}
\caption{Zeros of \(\widehat G_\nu\) (red, schematic) and the lines \(\re q=0.5,1.5\). Equation~\eqref{functional} uses the upper half of each line. For \(\log\widehat G_\nu\) the pole at \(q=1\) is removable. The next pole lies at \(q=2\).}\label{fig:contour}
\end{figure}

For a function \(h\) which is analytic in the strip between the imaginary axis and the displaced contour, real on the positive axis and of at most polynomial growth on the displaced contours, we define the functional
\begin{equation}
 \HH_\delta[h]=\frac12\im\int_0^\infty
 \frac{z^2h(iz)}{\sinh(\pi z)}\dd\omega,\qquad
 z=\omega-i\delta,\qquad q=iz=\delta+i\omega .
 \label{functional}
\end{equation}
We continue the logarithm from real positive \(q\). As \(\delta\to0^+\), its imaginary part increases by \(\pi\) at each \(a_j\). Each step contributes \(F(a_j)\). Deforming the contour for a finite product and then taking the limit gives
\begin{equation}
 \W_\nu=\HH_\delta[\log\widehat G_\nu],\qquad
 \HH_\delta[1]=0,\qquad \HH_\delta[q]=\frac1{16}
 \quad (0<\delta<1).
 \label{contour}
\end{equation}
The real segment contributes no imaginary part. If \(h(1)=0\) the pole at \(q=1\) is removable. Thus the first equality holds for \(0<\delta<2\) for the normalized logarithm (figure~\ref{fig:contour}).

\subsection{Matching of the horizon and AdS solutions}\label{matchsec}

We now evaluate \(\log\widehat G_\nu\) for \(x\ll1\) by matching the solutions of the two regions. At fixed \(u\) and \(x\ll1\), \(f\simeq1-u\). With \(\alpha=(1+q)/2\), the regular Schwarzschild solution~\cite{r17} and the leading terms of its two Frobenius series for noninteger \(q\) at \(u\ll1\) are
\begin{align}
 Y_{\rm in}&=u^\alpha\,{}_2F_1(\alpha,\alpha;1;1-u),\notag\\
 Y_{\rm in}&\sim A_{\rm h}(q)(r/r_h)^{q-1}
          +A_{\rm h}(-q)(r/r_h)^{-q-1},\qquad
 A_{\rm h}(q)=\frac{\Gamma(q)}{\Gamma((q+1)/2)^2}.
 \label{inner}
\end{align}
In the outer region we keep \(w=r/L\) fixed and take \(f\simeq1+w^2\). The solution proportional to \(w^{q-1}\) at small \(w\) and its source coefficient are
\begin{align}
 Y_{\rm out}&=w^{q-1}{}_2F_1\left(\frac{q+1-\nu}{2},
                    \frac{q+1+\nu}{2};q+1;-w^2\right),\notag\\
 D_\nu(q)&=\lim_{w\to\infty}w^{2-\nu}Y_{\rm out}
 =\frac{\Gamma(q+1)\Gamma(\nu)}
        {\Gamma((q+1+\nu)/2)^2}.
 \label{outer}
\end{align}
In the overlap \(r_h\ll r\ll L\), \((r/r_h)^{q-1}=\ee^{(q-1)B}w^{q-1}\). On the imaginary axis the two powers in eq.~\eqref{inner} have equal magnitude. At \(q=1\) we use the regular limit \(Y_{\rm in}=A_{\rm h}(1)=1\). On the displaced contour \(\re q=\delta>0\), the second is subleading. Matching the coefficients of the first power gives
\begin{equation}
 \log\widehat G_\nu(q)=(q-1)B+\log A_{\rm h}(q)
             +\log\frac{D_\nu(q)}{D_\nu(1)}+o(1) .
 \label{matching}
\end{equation}
Appendix~\ref{uniform} justifies the matching under the integral. Substitution into eq.~\eqref{contour} gives
\begin{align}
 \W_\nu(x)&=\frac{B}{16}+C(\nu)+o(1),\notag\\
 C(\nu)&=C_{\rm h}+C_{\rm AdS}(\nu),\qquad
 C_{\rm h}=\HH_\delta[\log A_{\rm h}],\qquad
 C_{\rm AdS}(\nu)=\HH_\delta[\log(D_\nu/D_\nu(1))].
 \label{offset}
\end{align}
For \(m=0\) the normalizations in eqs.~\eqref{inner} and~\eqref{outer} give \(C_{\rm h}=-0.03402112843\) and \(C_{\rm AdS}(2)=-0.01894971850\). Their sum is evaluated in appendix~\ref{mellin},
\begin{align}
 C=C(2)&=\frac{7\zeta(3)}{4\pi^2}+\frac{13}{2}\zeta'(-1)
       +5\zeta'(-3)+\frac12\log\pi+\frac{109}{360}\log 2\notag\\
 &=-0.0529708469277342\ldots .
 \label{constant}
\end{align}
Accordingly, \(Z_+/Z_-\sim\ee^C(L/r_h)^{1/16}\). Replacing \(L\) in the logarithm by \(\ell_0\) shifts the finite term by \(\log(L/\ell_0)/16\).

The near-horizon solution is common to all fixed \(\nu\). Subtracting the massless result therefore isolates the AdS contribution,
\begin{equation}
 C(\nu)-C(2)=\int_0^\infty
 \frac{\ee^{-(\nu+2)t}-\ee^{-4t}}{(1+\ee^{-t})^4}\frac{\dd t}{t},
 \qquad
 \frac{\dd C}{\dd\nu}=-\int_0^1\frac{v^{\nu+1}}{(1+v)^4}\dd v .
 \label{cmass}
\end{equation}
Thus \(C(\nu)\) decreases and is convex. For two different masses the logarithms cancel and the difference of the relative determinants has a finite small-radius limit.

Equations~\eqref{offset}--\eqref{cmass} are the second main result of this work. For a small black hole the ratio \(Z_+/Z_-\) grows as a power of \(L/r_h\) with the mass-independent exponent \(1/16\), whereas the mass enters only through the constant \(C(\nu)\). It is worth comparing this behaviour with the BTZ quotient, for which the corresponding quantity grows as \(\pi/(8x)\) for \(x\to0\) (appendix~\ref{btz}). The difference originates from the static spectrum. Its level spacing is \(\pi/B\) in five dimensions and \(2x\) in three dimensions.

\section{Large black holes and scalar screening}\label{large}

We now turn to the large black hole, \(x\gg1\), which has positive heat capacity. In this limit the static levels grow linearly with \(x\) and eq.~\eqref{odd} is dominated by the lowest level with a single winding. As a result, \(\W_\nu\) is exponentially small. In this section we determine the exponent, the prefactor and the first three corrections for the massless field. They give eq.~\eqref{introlarge} and its refinement.

For \(m=0\), let \(c_j^2\) and \(v_j\) denote the eigenvalues and normalized eigenfunctions of \(\Ap=\Ap^{(2)}\), with \(c=c_0\). Since \(1\leq\As\leq\Ap/2\), we expand \(x^{-2}\Ax^{(2)}=\Ap+x^{-2}\As\) about the planar limit. Perturbation theory gives
\begin{align}
 a_0^2&=c^2x^2+d+\frac{e_2}{x^2}+O(x^{-4}),\notag\\
 d&=\langle v_0,\As v_0\rangle-1,\qquad
 e_2=-\sum_{j\geq1}\frac{|\langle v_j,\As v_0\rangle|^2}{c_j^2-c^2}.
 \label{pert}
\end{align}
The term \(-1\) in \(d\) is due to the angular eigenvalue \(n^2-1\). Using the representation in appendix~\ref{matrix}, we find
\begin{equation}
 c=3.40406555854,\qquad c_1=5.87597,\qquad
 d=2.295287218,\qquad e_2=-0.21388622 .
 \label{planumbers}
\end{equation}
In eq.~\eqref{odd} the lowest mode winds once around the noncontractible cycle of \(\RP^3\). The next radial mode and the next winding are suppressed relative to this term by \(O(\ee^{-\pi(c_1-c)x})\) and \(O(\ee^{-2\pi cx})\), respectively. Hence
\begin{align}
 a_0&=cx+\frac{d}{2cx}
     +\left(\frac{e_2}{2c}-\frac{d^2}{8c^3}\right)x^{-3}+O(x^{-5}),\notag\\
 \Srad(x)&\equiv\frac{\ee^{\pi cx}}{c^2x^2}\W(x)
 \simeq \frac{a_0^2+2a_0/\pi+2/\pi^2}{c^2x^2}\ee^{-\pi(a_0-cx)} .
 \label{scaled}
\end{align}
Expanding the exponential and the prefactor, we obtain
\begin{equation}
 \W(x)=c^2x^2\ee^{-\pi cx}
 \left(1+\frac{k_1}{x}+\frac{k_2}{x^2}+\frac{k_3}{x^3}+O(x^{-4})\right),
 \label{overview2}
\end{equation}
where
\begin{align}
 k_1&=\frac{2}{\pi c}-\frac{\pi d}{2c}=-0.87213625,\notag\\
 k_2&=\frac{2}{\pi^2c^2}+\frac{\pi^2d^2}{8c^2}=0.57839108,\notag\\
 k_3&=-\frac{\pi d^2}{8c^3}-\frac{\pi^3d^3}{48c^3}
          -\frac{\pi e_2}{2c}=-0.15177979 .
 \label{ks}
\end{align}
The terms linear in \(d\) cancel in \(k_2\). The second-order shift \(e_2\) first contributes to \(k_3\).

Equations~\eqref{overview2} and~\eqref{ks} are the third main result of this work. Their physical content is the following. The lowest normalizable static mode gives the first pole \(k_{\rm sp}^2=-\scrm^2\) of the planar scalar two-point function~\cite{r13,r14}, where \(\scrm\) is the screening mass. With \(\xi_\Phi=1/\scrm\), the leading suppression is \(\exp(-\pi L/\xi_\Phi)\). The distance \(\pi L\) separates antipodal points on the boundary sphere, while the factor \(c^2x^2\) follows from the angular trace. In other words, the identification is detected through the correlation between antipodal points, which is screened in the thermal state. The corrections in powers of \(1/x\) are due to the curvature of the boundary sphere and vanish in the planar limit.

At fixed Hawking temperature, eq.~\eqref{branches} gives \(x_+=\thh-1/(2\thh)+O(\thh^{-3})\). The shift of the horizon changes the exponent of eq.~\eqref{overview2} at order \(\thh^{-1}\) and the prefactor only at order \(\thh^{-2}\). Keeping the shift in the exponent, we find
\begin{equation}
 \W(x_+)=c^2\thh^2\exp\left[-\pi L\scrm+\frac{\pi c}{2\thh}\right]
 \left[1+\frac{k_1}{\thh}+O(\thh^{-2})\right],
 \qquad \scrm=c\pi T_H .
 \label{overviewT}
\end{equation}
The first relative correction is \(k_1\), as at fixed radius. Since \(\pi c/2=5.347\), an expansion of the second term in the exponent in powers of \(\thh^{-1}\) is useful only for \(\thh\gg5\). At fixed temperature we therefore evaluate eq.~\eqref{overview2} at \(x=x_+(\thh)\).

\section{Numerical results}\label{num}

The analytical results of sections~\ref{small} and~\ref{large} hold for \(x\ll1\) and \(x\gg1\), respectively. In this section we evaluate \(\W_\nu\) numerically with three aims. We verify eq.~\eqref{master} by independent methods. We obtain \(\W_\nu\) at the intermediate radii, which include the minimum temperature and the Hawking--Page temperature of the cover. We also test the two limiting forms and determine their ranges of validity.

\subsection{Methods}

We use three independent evaluations of \(\W_\nu\). The first is the spectral sum in eq.~\eqref{master}. We diagonalize the tridiagonal matrix in appendix~\ref{matrix} with 96 Jacobi polynomials and retain 24 levels. As a check, we construct the quadratic form by Gauss--Legendre quadrature with \(2N+20\) points, \(N=48,64\), and retain 16 levels. The second is the heat-kernel integral in eq.~\eqref{angular} with the same spectrum. The third is the contour representation in eq.~\eqref{contour}, where \(\log\widehat G_\nu\) follows from a Riccati equation for the radial solution. This evaluation does not use the eigenvalues. For small \(x\) we also solve eq.~\eqref{throat} by finite differences. The details of these methods and the numerical precision are given in appendix~\ref{numapp}.

\subsection{Intermediate radii and mass dependence}

\begin{table}[tb]\centering\small
\begin{tabular}{@{}lrrrrr@{}}\toprule
 \(x\)&\(T_H L\)&\(\lambda_0\)&\(a_0\)&\(\W\)&\(F(a_0)/\W\)\\\midrule
0.25&0.716197&3.137852&1.462140&$3.49344136\times10^{-2}$&0.947485\\
0.50 (HP)&0.477465&5.728157&2.174432&$6.89712968\times10^{-3}$&0.988477\\
$1/\sqrt2$ (min.)&0.450158&8.793525&2.791689&$1.52219061\times10^{-3}$&0.996927\\
1.00 (HP)&0.477465&14.709457&3.702628&$1.44468566\times10^{-4}$&0.999576\\
1.50&0.583568&29.281612&5.318046&$1.76835251\times10^{-6}$&0.999988\\
2.00&0.716197&49.595518&6.971049&$1.64086293\times10^{-8}$&0.9999997\\\bottomrule
\end{tabular}
\caption{The observable \(\W\) for the massless field and the fraction \(F(a_0)/\W\) of the lowest radial mode. HP denotes the Hawking--Page temperature on the cover. The largest relative deviation of the quadrature, heat-kernel and contour results from the tridiagonal sum is below \(10^{-10}\).}\label{tab:ein}

\end{table}

\begin{table}[tb]\centering
\begin{tabular}{@{}rrrrr@{}}\toprule
\(\nu\)&\(m^2L^2\)&\(C(\nu)\)&\(\W_\nu(1/2)\)&\(\W_\nu(1)\)\\\midrule
1&$-3$&$-0.01992620$&0.023019082&0.0019971845\\
1.5&$-1.75$&$-0.03831045$&0.012681339&0.00054547647\\
2&0&$-0.05297085$&0.0068971297&0.00014446857\\
2.5&2.25&$-0.06508720$&0.0037065337&0.000037323551\\
3&5&$-0.07537333$&0.0019703104&0.0000094478255\\
4&12&$-0.09214288$&0.00054115981&0.00000057676786\\\bottomrule
\end{tabular}
\caption{Mass dependence at the two radii with \(T_H L=3/(2\pi)\). The spectral and contour values in the last two columns agree within \(10^{-13}\) in absolute value. Equations~\eqref{offset} and~\eqref{cmass} give \(C(\nu)\) within \(5\times10^{-13}\) before rounding.}
\label{tab:mass}\end{table}

Table~\ref{tab:ein} gives \(\W\) for the massless field at six radii. They include the minimum temperature and the two black holes at the Hawking--Page temperature of the cover. The independent evaluations agree to \(10^{-10}\). Two features are worth noting. First, \(\W\) decreases by six orders of magnitude between \(x=0.25\) and \(x=2\), in accordance with the monotonicity shown in section~\ref{staticsec}. Second, the lowest radial mode dominates already at moderate radii. The excited modes contribute \(5.25\%\) at \(x=0.25\) and only \(0.0424\%\) at \(x=1\). The mass dependence is given in table~\ref{tab:mass}. It differs considerably between the branches. Increasing \(\nu\) from 1 to 4 reduces \(\W_\nu\) by a factor of about 43 at \(x=1/2\) and by more than three orders of magnitude at \(x=1\). This is consistent with the two limits. For a small black hole the mass enters only through the constant \(C(\nu)\), whereas for a large black hole it changes the exponent.

\subsection{Tests of the limiting forms}

\begin{table}[tb]\centering
\begin{tabular}{@{}rrrrr@{}}\toprule
 \(B\)&Mesh&Connection&Refinement&Discrepancy\\\midrule
4&$-0.05308085190$&$-0.05308085163$&$2.49\times10^{-10}$&$2.67\times10^{-10}$\\
8&$-0.05297094778$&$-0.05297094711$&$6.23\times10^{-10}$&$6.67\times10^{-10}$\\
12&$-0.05297084805$&$-0.05297084698$&$9.99\times10^{-10}$&$1.07\times10^{-9}$\\
16&$-0.05297084840$&$-0.05297084693$&$1.37\times10^{-9}$&$1.47\times10^{-9}$\\\bottomrule
\end{tabular}
\caption{Massless \(\W-B/16\). Mesh denotes the extrapolation with \(h=0.02\) and Connection the contour calculation. The final columns give the absolute change on halving the spacings and the absolute mesh--contour difference, both before rounding.}
\label{tab:grid}
\end{table}

\begin{figure}[tb]\centering
\paperfigure{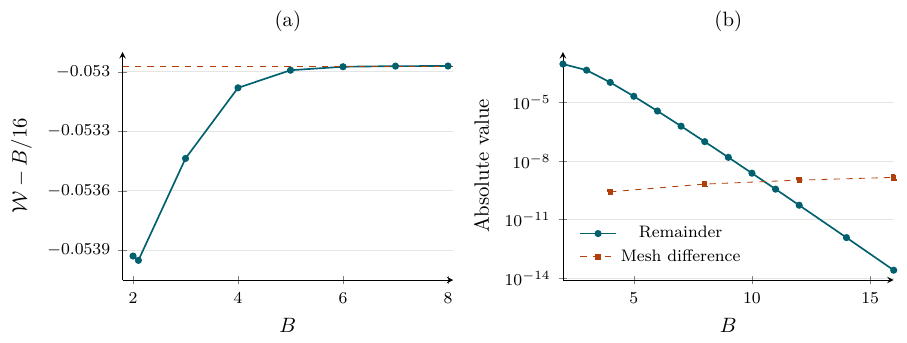}
\caption{Massless field. (a) The subtracted determinant and \(C(2)\) (dashed). (b) The absolute remainder \(|\W_{\rm contour}-B/16-C(2)|\) and the difference \(|\W_{\rm mesh}-\W_{\rm contour}|\). The double-precision remainders at \(B=14\) and \(16\) deviate from the 34-digit values of appendix~\ref{secularapp} by \(0.03\%\) and \(0.3\%\), respectively.}\label{fig:limits}
\end{figure}

We first test the small-radius law. Table~\ref{tab:grid} and figure~\ref{fig:limits}(a) show that \(\W-B/16\) approaches the constant \(C(2)\) in eq.~\eqref{constant}. At \(B=16\) the contour value agrees with \(C(2)\) to the ten digits shown. The minimum of \(\W-B/16\) in figure~\ref{fig:limits}(a) occurs at \(B\simeq2.10\), where \(-x\partial_x\W=1/16\). The subtraction produces this minimum while \(\W\) increases monotonically with \(B\). At large \(B\) the mesh error exceeds the remainder (table~\ref{tab:grid}). A fit to the contour results for \(B=4,\ldots,8\) gives \(\ee^{2B}[\W-B/16-C]\simeq0.23449-0.14059B\). The slope agrees with the coefficient \(-9/64\) of the first correction, which is examined in appendix~\ref{secularapp}. As for the range of validity, the leading form \(B/16+C\) deviates from \(\W\) by \(3.6\%\) at \(x=0.25\) and by \(13\%\) at \(x=0.3\). It vanishes at \(x=\ee^{16C}=0.428\). Therefore the small-radius law is quantitatively accurate only for \(x\lesssim0.25\).

\begin{table}[tb]\centering
\begin{tabular}{@{}rrrrr@{}}\toprule
\(x\)&\(\Srad\)&\(r_1\)&\(r_2\)&\(r_3\)\\\midrule
5&0.847451&$-0.762747$&0.546948&$-0.157216$\\
10&0.918415&$-0.815845$&0.562909&$-0.154820$\\
20&0.957820&$-0.843600$&0.570722&$-0.153380$\\
40&0.978556&$-0.857772$&0.574576&$-0.152600$\\
60&0.985624&$-0.862539$&0.575852&$-0.152331$\\
\(\infty\)&1&$-0.872136$&0.578391&$-0.151780$\\\bottomrule
\end{tabular}
\caption{Large-radius corrections. With \(\Srad\) defined in eq.~\eqref{scaled}, \(r_1=x(\Srad-1)\), \(r_2=x(r_1-k_1)\) and \(r_3=x(r_2-k_2)\). Doubling the planar matrix dimension from 24 to 48 changes the limiting coefficients by less than \(2\times10^{-11}\).}
\label{tab:large}
\end{table}

We next test the large-radius expansion. For large \(x\) we evaluate \(\Srad\) using \(\exp[-\pi(l a_j-cx)]\) in the sum. The quantities \(r_1\), \(r_2\) and \(r_3\) in table~\ref{tab:large} approach the coefficients \(k_1\), \(k_2\) and \(k_3\) in eq.~\eqref{ks}. Even when the lowest mode dominates, curvature corrections are appreciable. At \(x=5\) the planar result overestimates \(\W\) by \(18.0\%\). Including \(k_1,k_2\) reduces the discrepancy to \(0.15\%\). With \(k_3\) included, eq.~\eqref{overview2} deviates from \(\W\) by \(2.2\%\) at \(x=1/\sqrt2\) and by less than \(0.9\%\) for \(x\geq1\). Hence eq.~\eqref{overview2} describes the entire large black hole branch. Finally, appendix~\ref{btz} checks the normalization of our method against the known result for the BTZ black hole.

\section{Boundary interpretation and physical consequences}\label{physics}\label{temp}

We now discuss the meaning of the results. We address three points, namely the quantity computed by \(\W_\nu\) in the dual field theory (section~\ref{boundarysec}), its consequences for the two black holes at the same Hawking temperature (section~\ref{branchsec}) and its counterpart at fixed energy (section~\ref{micro}). Throughout this section the black hole is treated as a single smooth saddle. The limitations of this assumption are stated where they apply.

\subsection{Crosscap states and the boundary interpretation}\label{boundarysec}

The conformal boundary \(Y\) in eq.~\eqref{spaces} is the cylinder \([0,\beta/2]\times S^3\) of figure~\ref{fig:geometry}(b) with antipodal points of \(S^3\) identified at each end. A neighbourhood of such an end is \(\RP^4\) with an open ball removed, which is called a crosscap. In the boundary theory quantized on \(S^3\), the Euclidean path integral over a crosscap prepares a state on its boundary \(S^3\). This is the crosscap state \(|{\cal C}_\sigma\rangle\)~\cite{r7,wei}, the counterpart of a boundary state for a non-orientable manifold. Here \(\sigma\) denotes the sign acquired by the operator dual to \(\Phi_\sigma\) under the identification. The crosscap state is not normalizable, but its evolution in Euclidean time has a finite norm. Since the two crosscaps of \(Y\) are separated by the Euclidean time \(\beta/2\), the partition function on \(Y\) is the amplitude
\begin{equation}
 {\cal A}_\sigma(\beta)=
 \langle{\cal C}_\sigma|\ee^{-\beta H/2}|{\cal C}_\sigma\rangle
 =\big\|\ee^{-\beta H/4}|{\cal C}_\sigma\rangle\big\|^2 .
 \label{crosscap}
\end{equation}
With \(H|n\rangle=E_n|n\rangle\) on \(S^3\) and energies measured above the vacuum,
\begin{equation}
 {\cal A}_\sigma(\beta)=\int_0^\infty\dd E\,\rho_{{\cal C},\sigma}(E)\ee^{-\beta E/2},
 \qquad
 \rho_{{\cal C},\sigma}(E)=\sum_n|\langle n|{\cal C}_\sigma\rangle|^2\delta(E-E_n).
 \label{crossdensity}
\end{equation}
For a scalar primary the overlap divided by the vacuum overlap gives the one-point coefficient on \(\RP^4\) in radial normalization~\cite{gkz}. Equation~\eqref{crossdensity} includes the allowed primaries and their descendants.

We can now state the quantity computed by \(\W_\nu\). The sign \(\sigma\) specifies the gluing of the probe field at the crosscaps. It is fixed by the reflection that defines the boundary theory on \(Y\). The amplitudes \({\cal A}_+\) and \({\cal A}_-\) therefore belong to two theories that differ in the parity of one field. On a common saddle the probe contributes \(\sigma\W_\nu/2\) to \(\log{\cal A}_\sigma\) by eq.~\eqref{pair}. If only this sign changes, the probe multiplies the ratio of equally normalized amplitudes on the same saddle by \(\exp(\W_\nu)>1\). In other words, the crosscap state with the even gluing has the larger norm after the Euclidean evolution. Under these conditions the determinant ratio constrains a sum of squared overlaps through eq.~\eqref{crossdensity}. Note that reflection positivity alone imposes no ordering on the two norms.

On the orientable cover the type IIB dilaton and axion are massless and dual to operators of opposite parity~\cite{r14}. Identifying them with our two fields on the quotient would require a consistent action on the internal space, gauge indices, fermions and five-form flux~\cite{cr,hn}. We make no such assumption. If they did form such a pair, their image contributions would cancel by eq.~\eqref{pair}.

\subsection{The two branches at fixed temperature}\label{branchsec}

Before comparing the two black holes, we specify the saddles under consideration. On thermal AdS the identification has fixed points at \(r=0\), \(\tau=0,\beta/2\), each with link \(\RP^4\). The usual Hawking--Page analysis~\cite{hp,witten} therefore does not determine the low-temperature filling of \(Y\). No smooth black hole exists for \(T_H<T_{\min}\). For the Klein bottle in three dimensions, Maloney and Ross~\cite{r7} found one smooth saddle, the quotient of the BTZ black hole, and one saddle with an orbifold singularity. They argued that singular saddles must be included. In the holographic dual of crosscap conformal field theory of ref.~\cite{wei}, the BTZ quotient dominates at high temperature and a geometry with branes dominates at low temperature. We do not determine the corresponding saddles in five dimensions. We restrict the analysis to the smooth black hole solutions of eq.~\eqref{branches} and do not claim that they dominate.

We first recall the classical actions. On the cover \(M_{\rm BH}=3\pi\mu/(8G_5)\) above the AdS vacuum and \(S_{\rm BH}=\pi^2r_h^3/(2G_5)\). The free quotient halves the bulk and boundary actions. With \(F_{\rm cov}=M_{\rm BH}-T_H S_{\rm BH}\), we find
\begin{equation}
 F_{\rm cov}=\frac{\pi L^2}{8G_5}x^2(1-x^2),\qquad
 I_{\rm g}(x)=\frac{\beta}{2}F_{\rm cov}(x)+I_0(\beta).
\end{equation}
The reference term \(I_0\) cancels at fixed \(\beta\). Using \(x_++x_-=\thh\) and \(x_+x_-=1/2\), we obtain
\begin{equation}
 I_{\rm g}(x_-)-I_{\rm g}(x_+)
   =\frac{\pi^2 L^3}{16G_5}(\thh^2-2)^{3/2} .
 \label{actiongap}
\end{equation}
The large black hole has the smaller action. If the singular quotient of thermal AdS is admitted with action \(I_0(\beta)\), without contributions localized at the fixed points, it exchanges dominance with the large black hole at \(x_+=1\), as on the cover.

The small black hole has negative heat capacity. Its static, spherically symmetric negative mode~\cite{prestidge} is invariant under \(J\), since each term in \(A(r)\dd\tau^2+B_r(r)\dd r^2+D(r)\dd\Omega_3^2\) is even. This instability differs from the Gregory--Laflamme instability in an \(\mathrm{AdS}_5\times S^5\) embedding~\cite{hr}. There the black hole smeared over \(S^5\) has static threshold modes at \(r_h/L=0.4259\), \(0.3214\) and \(0.2478\) for the first three harmonics on \(S^5\), and is expected to be unstable below the first value~\cite{hr}. The leading form of eq.~\eqref{offset} is accurate to \(4\%\) only for \(x\leq0.25\) (section~\ref{num}). In such an embedding its regime of validity therefore lies below these thresholds, and the Kaluza--Klein modes contribute further image terms. Hence eq.~\eqref{offset} is a result for a five-dimensional theory with a finite number of light fields. The semiclassical small-radius limit also requires \(\ell_{\rm micro}\ll r_h\ll L\), where \(\ell_{\rm micro}\) includes the Planck length and, when applicable, the string length.

\begin{figure}[tb]\centering
\paperfigure{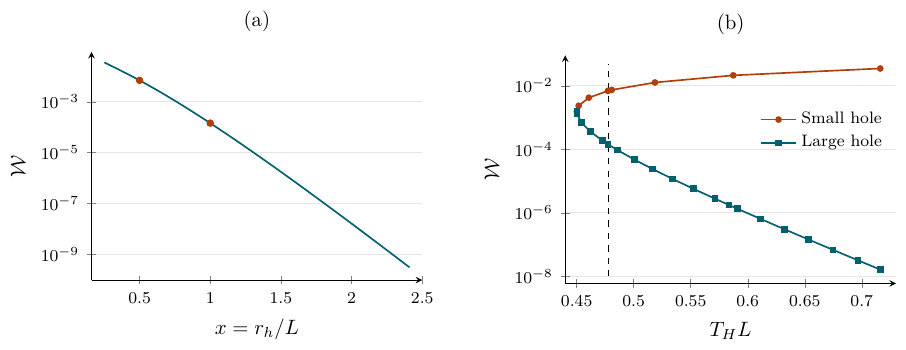}
\caption{Massless \(\W\) versus (a) radius and (b) temperature. The red points in (a) and the vertical dashed line in (b) mark \(x_-=1/2\) and \(x_+=1\) at the Hawking--Page temperature of the cover. The branches meet at \(T_{\min}\).}\label{fig:branches}
\end{figure}

We now compare the one-loop effect on the two branches. Since \(\partial_x\W<0\), increasing \(T_H\) enhances \(\W\) on the small branch and suppresses it on the large branch (figure~\ref{fig:branches}). For \(\thh\gg1\), \(x_-\sim(2\thh)^{-1}\) and \(x_+\sim\thh-(2\thh)^{-1}\). Equations~\eqref{offset} and~\eqref{overviewT} give
\begin{equation}
 \W(x_-)=\tfrac1{16}\log(2\thh)+C+o(1),\qquad
 \W(x_+)\sim c^2\thh^2\exp\left[-\pi c\thh+\frac{\pi c}{2\thh}\right].
\end{equation}
At the covering Hawking--Page temperature \(T_H L=3/(2\pi)\) we find
\begin{equation}
 \frac{\W(1/2)}{\W(1)}=47.7414,\qquad
 \left.\frac{Z_+}{Z_-}\right|_{1/2}=1.00692097,\qquad
 \left.\frac{Z_+}{Z_-}\right|_1=1.00014448 .
\end{equation}
The factor \(47.7414\) refers to the logarithms. Thus the identification affects the small black hole much more strongly than the large one at the same temperature. However, for finitely many fields this enhancement cannot offset the classical action difference \(\pi^2 L^3/(128G_5)\) in the semiclassical limit. The one-loop effect therefore does not change the ordering of the two saddles.

The temperature dependence of \(\W\) also determines an energy difference. For \(\beta\)-independent crosscap states on the same large black hole saddle, the massless probe contributes to \(\delta E_\Phi=\langle H\rangle_+-\langle H\rangle_-\) through
\begin{equation}
 L\,\delta E_\Phi=-2\partial_{\beta/L}\W
  =-\frac{(1+2x^2)^2}{\pi(1-2x^2)}\frac{\dd\W}{\dd x},
 \qquad x>1/\sqrt2 .
 \label{energy}
\end{equation}
The factor of two follows from the propagation time \(\beta/2\). At \(x=1\) we obtain \(L\,\delta E_\Phi=-0.0034722\). The negative sign means that the state with the even gluing has the lower energy. The divergence of this single-saddle expression at \(x=1/\sqrt2\) reflects \(\dd T_H/\dd x=0\).

\subsection{Spectral weight at fixed energy}\label{micro}

Finally, we consider the counterpart of \(\W_\nu\) at fixed energy. According to eq.~\eqref{crossdensity}, the amplitude is the Laplace transform of the spectral weight \(\rho_{{\cal C},\sigma}(E)\) of the crosscap state. Inverting eq.~\eqref{crossdensity} with \(t_{\cal C}=\beta/2\) and subtracting \(I_0\), we use \(\dd S_{\rm BH}=\beta\,\dd M_{\rm BH}\) to obtain
\begin{align}
 {\cal I}_E(t_{\cal C})&=t_{\cal C}(E-M_{\rm BH})+\tfrac12 S_{\rm BH},
 &\partial_{t_{\cal C}}{\cal I}_E&=E-M_{\rm BH},\notag\\
 {\cal I}_E(t_*)&=\tfrac12 S_{\rm BH}(x_E),
 &x_E^2&=\frac{\sqrt{1+4y}-1}{2},\qquad
 y=\frac{8G_5E}{3\pi L^2}.
 \label{stationary}
\end{align}
The monotonicity of \(M_{\rm BH}\) fixes a unique \(x_E\) and \(t_*=\beta(x_E)/2\). Suppose that the same isolated saddle contributes to both transforms on a common contour, with all other fields unchanged. At fixed \(y\) away from the branch merger, stationarity makes the shift of \(t_*\) a higher-loop effect. The common Gaussian factor cancels, giving for the smoothed weights
\begin{equation}
 \left.\log\frac{\rho_{{\cal C},+}}{\rho_{{\cal C},-}}\right|_{\rm saddle,\ probe}
 =\W_\nu(x_E)
 =\frac{1}{32}\log\frac1y+C(\nu)+o(1),\qquad y\ll1 .
 \label{fixedenergy}
\end{equation}
Here \(x_E\sim\sqrt y\) after taking the semiclassical limit. Within these assumptions, the small-radius law of section~\ref{small} translates into the power law \(y^{-1/32}\) for the relative spectral weight of the two crosscap states at low energy. The logarithm describes crosscap overlaps. It gives no difference of ordinary black hole entropies. Equation~\eqref{fixedenergy} is subject to the restriction to a five-dimensional theory stated in section~\ref{branchsec}. In an \(\mathrm{AdS}_5\times S^5\) embedding the regime \(y\ll1\) lies below the thresholds quoted there.

On the small branch \(\partial_{t_{\cal C}}^2{\cal I}_E=2T_H^2\,\dd M_{\rm BH}/\dd T_H<0\), so the vertical inverse Laplace contour is locally a direction of ascent. The presence and stability of this saddle require a separate analysis of the gravitational contour and the energy constraint~\cite{marolf,msantos}.

\section{Conclusions and outlook}\label{end}

In this work, we have investigated the one-loop effect of the non-orientable identification on a quantum field in the five-dimensional Schwarzschild--AdS black hole. The observable is \(\W_\nu=\log(Z_+/Z_-)\), i.e., the difference of the one-loop effective actions of a pseudoscalar and a scalar of equal mass. The two fields obey the same local equation, and \(\W_\nu\) isolates the contribution of the identification, which is finite and independent of the regularization. For \(N_+\) real scalars and \(N_-\) real pseudoscalars of equal mass, the image contribution to the effective action is \((N_--N_+)\W_\nu/2\). It vanishes for equal multiplicities although \(Z_+>Z_-\) for each pair.

Our main results are summarized as follows. First, the different transformation properties of the two fields under the identification leave only the static modes in the relative determinant. The observable is a sum of positive terms over the static radial spectrum and decreases monotonically with the horizon radius and with the mass. Second, for the small black hole the Casimir energy difference on \(\RP^3\) fixes the power \(1/16\) in \(Z_+/Z_-\sim\ee^{C(\nu)}(L/r_h)^{1/16}\), while matching to the AdS boundary determines the mass dependence. This law holds for a single field in the five-dimensional theory. In an \(\mathrm{AdS}_5\times S^5\) embedding its regime of validity lies below the Gregory--Laflamme thresholds~\cite{hr}. Third, for the large black hole the screening length becomes much shorter than \(\pi L\) and the ratio approaches unity exponentially. With the first three corrections, the expansion describes the entire large black hole branch to about \(2\%\). At fixed temperature the shift of the horizon adds \(\pi c/(2\thh)\) to the exponent, which is not small for the radii studied here.

These results show that the non-orientability of the black hole, which enters the classical action only through the factor \(1/2\), is detected at one loop through the parity of the fields. The effect is carried by the static modes. It therefore probes the spatial correlation across the identification rather than the thermal fluctuations. For the large black hole this correlation is screened, and each partition function approaches the square root of that on the cover. For the small black hole the effect grows logarithmically. Accordingly, an increase in the Hawking temperature has opposite effects on the two branches. The larger matter contribution on the small branch does not overcome its classical suppression. In the dual field theory these statements concern the amplitudes between crosscap states. At fixed energy the same determinant gives the relative crosscap spectral weight provided the saddle contributes to both amplitudes. As a supplementary result, for a minimally coupled massless field a small positive Gauss--Bonnet coupling enhances \(\W\) on the small branch and suppresses it on the large branch at fixed temperature, away from their merger (appendix~\ref{gb}).

Several extensions of this work are worth investigating. First, it would be interesting to extend the calculation to metric fluctuations. In the planar supergravity limit the lightest metric channel has screening mass \(2.3361\pi T_H\), below the scalar value \(3.4041\pi T_H\)~\cite{r14}. Whether it contributes on the quotient depends on the projection of the metric and ghost fields. If it does, its image term decays more slowly than eq.~\eqref{overview2} and the scalar contribution is subleading for a large black hole. Second, the two \(\mathrm{Pin}^+\) structures allow a separate investigation of the fermionic determinant. Third, the geometry that fills the boundary \(Y\) below \(T_{\min}\) and the role of the singular quotient of thermal AdS remain to be determined. Finally, an embedding in type IIB supergravity would fix the parity of each field and the sum over the Kaluza--Klein modes. We leave these interesting topics for future investigation.

\section*{Acknowledgments}
NA is supported by the Research Capability Enhancement Program through a graduate student scholarship from the Faculty of Science, Khon Kaen University, which is gratefully acknowledged. PK gratefully acknowledges the financial support provided by the DPST (Development and Promotion of Science and Technology Talents Project) Scholarship. PK, PC and DS are supported by Thailand NSRF via PMU-B [grant number B39G690007]. DS has also received funding support from the Fundamental Fund of Khon Kaen University.

\paragraph{Use of AI tools.}
Generative AI tools (Claude Fable 5.2, Anthropic and ChatGPT Astra 6.2, OpenAI) were used to assist in drafting and grammatical correction of the manuscript text and numerical implementation. The authors directed this assistance, verified all scientific content and equations against their own calculations, and take full responsibility for the paper.

\section*{Data and code availability}
The accompanying numerical supplement contains the data plotted in the figures, the radial and contour calculations and the tests of the limiting expressions.

\appendix

\section{Small-radius expansion}\label{smallapp}
\subsection{Evaluation of the finite contribution}\label{mellin}

For \(0<\delta<1\) write \(\HH=\HH_\delta\). Reflection about the real \(q\) axis gives the first identity below. For \(h(q)=\ee^{-tq}\) with \(t>0\), closing to the right gives the second,
\begin{align}
 \HH[h]&=-\frac1{4i}\int_{\delta-i\infty}^{\delta+i\infty}
                 \frac{q^2h(q)}{\sin\pi q}\dd q,\notag\\
 \HH[\ee^{-tq}]&=-\frac12\sum_{n\geq1}(-1)^{n-1}n^2\ee^{-nt}
              =-\frac{v(1-v)}{2(1+v)^3},\qquad v=\ee^{-t}.
 \label{gen}
\end{align}
With \(\eta(z)=(1-2^{1-z})\zeta(z)\) and \(E_j=\eta'(-j)\), Mellin transformation of eq.~\eqref{gen} and its product with \(v\), followed by analytic continuation, gives
\begin{align}
 \HH[q^{-z}]&=-\tfrac12\eta(z-2),\notag\\
 \HH[(q+1)^{-z}]&=\tfrac12[\eta(z-2)-2\eta(z-1)+\eta(z)],\\
 \HH[\log q]&=\tfrac12 E_2,\qquad
 -2\HH[\log(q+1)]=E_2-2E_1+E_0 .\label{logs}
\end{align}
In the massless case, applying the duplication formula to eqs.~\eqref{inner} and~\eqref{outer} gives
\begin{equation}
 A_{\rm h}(q)D_2(q)=\frac{q\,2^{2q}}{\pi(q+1)^2}
   \left[\frac{\Gamma(q/2)}{\Gamma((q+1)/2)}\right]^2 .
\end{equation}
The logarithm of the gamma function ratio, after subtracting its value at \(q=1\), equals the integral of \((\ee^{-tq}-\ee^{-t})/[t(1+\ee^{-t})]\). This follows by differentiating with respect to \(q\), using the digamma integral and integrating back. Hence
\begin{align}
 2\HH\left[\log\frac{\Gamma(q/2)}{\Gamma((q+1)/2)}\right]
   &=-\int_0^\infty\frac{v(1-v)}{(1+v)^4}\frac{\dd t}{t},\notag\\
 \int_0^\infty t^{z-1}\frac{v(1-v)}{(1+v)^4}\dd t
   &=\frac{\Gamma(z)}6[2\eta(z-3)+3\eta(z-2)+\eta(z-1)] .
\end{align}
The square bracket vanishes at \(z=0\). Combining its derivative with eq.~\eqref{logs} and the term \(2q\log 2\) gives
\begin{equation}
 C=E_2-\frac{13}{6}E_1+E_0-\frac{E_3}{3}+\frac{\log 2}{8}.
\end{equation}
Equation~\eqref{constant} follows from \(\zeta'(-2)=-\zeta(3)/(4\pi^2)\), \(\zeta'(0)=-\log(2\pi)/2\) and the definition of \(\eta\).

For general \(\nu\), the derivative of the normalized outer logarithm is
\begin{equation}
 \partial_\nu\log\frac{D_\nu(q)}{D_\nu(1)}
 =\psi_0(1+\nu/2)-\psi_0((q+1+\nu)/2)
 =2\int_0^\infty\frac{v^{1+\nu}(\ee^{-tq}-v)}{1-v^2}\dd t ,
\end{equation}
where \(\psi_0\) denotes the digamma function. Applying eq.~\eqref{gen} and integrating from 2 to \(\nu\) gives eq.~\eqref{cmass}. The subtraction at \(q=1\) also makes the integral regular at the origin.

\subsection{Uniformity of the leading matching approximation}\label{uniform}

We justify eq.~\eqref{offset} at fixed \(\nu\geq1\) on \(q=1/2+i\omega\).

\paragraph{Radial counting function.}
Let \(N_B(a)\) count the \(a_j\leq a\) in eq.~\eqref{throat}. Cut the interval at \(D,B-D\) with \(D>1\) and \(\epsilon=(\nu^2+4)\ee^{-2D}<1\). In the middle interval of length \(l_B=B-2D\), \(|f-1|,V_\nu\leq\epsilon\). Dirichlet and Neumann bracketing give the lower and upper counts
\begin{equation}
 \frac{l_B}{\pi}\sqrt{\frac{(a^2-\epsilon)_+}{1+\epsilon}}-1,
 \qquad 1+\frac{l_Ba}{\pi\sqrt{1-\epsilon}},
\end{equation}
respectively. On \(0<s<D\), \(f\geq\kappa_Ds\) with \(\kappa_D=(1-\ee^{-2D})/D\). The regular comparison solution \(J_0(2a\sqrt{s/\kappa_D})\) gives a constant mode and the Neumann roots of \(J_1\). Since the \(n\)th positive root exceeds \(n\pi\), the count is at most \(1+2a\sqrt{D/\kappa_D}/\pi\).

For \(z=s-B\geq-D\) and large \(B\), \(f\geq\ee^{2z}\). Dropping \(V_\nu\) gives the lower operator \(-\partial_z\ee^{2z}\partial_z\). With \(v=\ee^{-z}\) the square integrable solution \(vJ_1(av)\) gives \(J_0(a\ee^D)=0\) at the Neumann end. This adds at most \(2+a\ee^D/\pi\) levels. Taking \(B\to\infty\) followed by \(D\to\infty\), we obtain
\begin{equation}
 N_B(a)\leq C_\nu(1+B)(1+a),\qquad
 \lim_{B\to\infty}\frac{N_B(a)}B=\frac{a}{\pi} .
 \label{count}
\end{equation}
Integrating against \(-F'(a)\) gives eq.~\eqref{density}.

\paragraph{Endpoint estimates.}
Write \(Q=1+|q|\), \(s_m=B/2\). In the inner region the regular solution obeys
\begin{equation}
 Y_q(s)=1+\int_0^s\frac{\ee^{-2v}}{f(v)}
 \int_0^v\ee^{2w}[q^2-1+M_\Phi^2\ee^{2(w-B)}]Y_q(w)\dd w\,\dd v .
\end{equation}
For \(0\leq s\leq1\), \(f/(1-\ee^{-2s})=1+\ee^{-2B}(1+\ee^{2s})\). The inner integral cancels the zero of \(f\) and the Volterra bound is \(\exp[(Q^2+|M_\Phi^2|)/2]\). Subtracting the limiting equation bounds the errors in the value and flux at \(s=1\) by \(C_\nu\ee^{-2B}\exp(C_\nu Q^2)\). Here \(C_\nu\) denotes constants independent of \(B,\omega\).

To control the solution at the other end, let \(Y_N\sim\ee^{-(2+\nu)z}\) be normalizable with unit leading coefficient. Write \(Y_N=\ee^{-(2+\nu)z}\chi\), \(R_f=(\partial_z f)/f-2\), \(f=f(B+z)\). The differential equation becomes \(\chi''-2\nu\chi'={\cal S}\), with
\begin{equation}
 {\cal S}=-R_f\chi'+
 \left[(2+\nu)R_f+(q^2-1)/f+M_\Phi^2(\ee^{2z}/f-1)\right]\chi .
\end{equation}
The integral solution satisfying \(\chi(\infty)=1\) is
\begin{align}
 \chi(z)&=1+\int_z^\infty
      \frac{1-\ee^{-2\nu(w-z)}}{2\nu}{\cal S}(w)\dd w,\notag\\
 \chi'(z)&=-\int_z^\infty\ee^{-2\nu(w-z)}{\cal S}(w)\dd w .
\end{align}
For \(z\geq-1\) both kernels are bounded by one. The coefficients in \({\cal S}\) are bounded by \(C_\nu Q^2\ee^{-2z}\), and their differences from the pure AdS coefficients by \(C_\nu Q^2\ee^{-2B-2z}\). Since the integral of \(\ee^{-2z}\) on this interval is \(\ee^2/2\), iteration gives the same error bound at \(z=-1\) as for the inner end.

\paragraph{Matching and the contour tail.}
Use the vector \((\Psi,f\partial_s\Psi)^t\), where \(\Psi=\ee^sY_q\) on the left and \(\Psi=\ee^zY_N\) on the right. The transfer matrix has zero diagonal and off-diagonal elements \(1/f,q^2+V_\nu\). Changing to the basis with columns \((1,\pm q)^t\) gives the free matrix \(\operatorname{diag}(q,-q)\) plus a perturbation \(E\). On \(1\leq s\leq B-1\),
\begin{equation}
 \|E(s)\|\leq C_\nu Q^2(\ee^{-2s}+\ee^{-2(B-s)}).
\end{equation}
Over a distance \(l\) toward \(s_m\) the free propagator has norm at most \(\ee^{l/2}\). Inserting \(E-\widetilde E\) between the exact propagators and iterating the integral equation gives
\begin{equation}
 \ee^{-l/2}\|U_E(l)-U_{\widetilde E}(l)\|
 \leq\exp(\|E\|_1+\|\widetilde E\|_1)\|E-\widetilde E\|_1 .
\end{equation}
On either half the integrated difference from the limiting problem is at most \(C_\nu Q^2\ee^{-B}\). The missing tail of the growing coefficient is \(O(\ee^{-B})\) up to \(\exp(C_\nu Q^2)\). With the same factor the scaled second component is bounded by a constant times
\begin{equation}
 \ee^{-s_m}+\int_1^{s_m}\ee^{-(s_m-v)}\ee^{-2v}\dd v
 \leq (1+\ee^{-1})\ee^{-B/2}
\end{equation}
on the left, and similarly on the right.

The Wronskian \(\ee^{2z}f(Y_N\partial_zY_q-Y_q\partial_zY_N)\) equals \(2\nu G_\nu(q)\). The limiting growing solutions in this Wronskian give \(2\nu\ee^{(q-1)B}A_{\rm h}(q)D_\nu(q)\). Stirling's formula bounds the inverse product of the amplitudes by a power of \(Q\) on this line. We thus obtain a relative error of order \(\exp[-B/2+C_\nu Q^2]\). The normalization at \(q=1\) follows by the same real transfer estimate with free growth \(\ee^l\) and a decaying component \(O(B\ee^{-B})\). For \(0\leq\omega\leq K\log B\), with fixed \(K\), these errors vanish uniformly. Continuation from \(\omega=0\) then fixes the logarithm.

Finally split eq.~\eqref{product} at \(a_j=2(1+\omega)\). Below the split each logarithm is bounded by \(C[1+\log(2+\omega)]\). Above it the bound is \(C(1+\omega)^2/a_j^2\). Equation~\eqref{count} gives the majorant \(C_\nu(1+B)(1+\omega)^3\) for the sum and the same estimate suffices for the matched expression. The tail of eq.~\eqref{functional} beyond \(K\log B\) is therefore \(O((1+B)(1+\log B)^5 B^{-\pi K})\). Taking \(K>2/\pi\) justifies the integrated constant term for fixed \(\nu\). This estimate is not uniform in a mass growing with \(B\).

\subsection{First correction to the small-radius law}\label{secularapp}

Here we examine the remainder in eq.~\eqref{offset}, which is of order \(x^2B\). To this end, put \(p=q-1\), \(t_{\rm h}=\ee^{-2s}\), \(t_{\rm A}=\ee^{2(s-B)}\) and \(M_\Phi^2=m^2L^2\). The first corrections in the overlap are
\begin{equation}
 Y_q\ \propto\ \ee^{ps}\left[1-\frac{p}{4}t_{\rm h}
     +\frac{M_\Phi^2-p(p+4)}{4(p+2)}t_{\rm A}+\cdots\right] .
\end{equation}
The eigenvalues of \(\partial_s^2+2\partial_s+1-q^2\) on \(\ee^{(p\pm2)s}\) are \((q\pm2)^2-q^2\). The mixed term \(t_{\rm h}t_{\rm A}=x^2\) multiplies \(\ee^{ps}\) with coefficient \([3(q^2-1)-M_\Phi^2]/2\). Its cancellation shifts \(p\) by \(x^2\gamma(q)\), where \(\gamma(q)=-3(q-q^{-1})/4+M_\Phi^2/(4q)\).

At fixed \(q\) with \(1<\delta<2\) the second power in eq.~\eqref{inner} is suppressed by \(x^{2\delta}\) at the outer end. Formally normalizing the exponent shift at \(q=1\) permits a return to the first strip, where \(\HH_\delta[q^{-1}]=-1/8\). The formal coefficient of \(x^2B\) is then
\begin{equation}
 S_\nu^{\rm formal}=\HH_\delta[\gamma(q)-\gamma(1)]
 =-\frac9{64}-\frac{m^2L^2}{32},\qquad
 R_\nu(B)=\ee^{2B}\left[\W_\nu-\frac{B}{16}-C(\nu)\right].
 \label{secular}
\end{equation}
The factor \(\ee^{2B}\) amplifies round-off, so we evaluate \(R_\nu\) with 34-digit arithmetic. We continue the Frobenius series of \(Y_q\) at the horizon through Taylor expansions at \(u=2^{-k}\) and take its Wronskian with the normalizable solution at small \(u\). For \(\nu=1,2,4\) the slopes \([R_\nu(10)-R_\nu(8)]/2\) are \(-0.046875\), \(-0.140625\) and \(-0.515621\), respectively. The largest absolute deviation from eq.~\eqref{secular} for the six masses in table~\ref{tab:mass} is \(3.7\times10^{-6}\). For \([R_\nu(12)-R_\nu(10)]/2\) it decreases to \(1.0\times10^{-7}\). This test is numerical since the fixed-\(q\) expansion does not control the tail after rescaling by \(\ee^{2B}\). Appendix~\ref{uniform} proves the \(o(1)\) remainder in eq.~\eqref{offset}.

\section{Spectral methods and normalization}\label{spectralapp}
\subsection{Matrix elements and bounds on the static spectrum}\label{matrix}

For the general mass the orthonormal functions are
\begin{equation}
 e_j=u^{p_0}\sqrt{2j+\nu+1}\,P_j^{(0,\nu)}(2u-1),\qquad
 p_0=1+\nu/2 .
\end{equation}
The full radial operator maps \(u^p\) to
\begin{equation}
 b[\nu^2-4(p-1)^2]u^{p-1}-4p(p-1)u^p+4(1+b)p^2u^{p+1}.
\end{equation}
The coefficient of the lowest power vanishes at \(p=p_0\). The degree increases by at most one and symmetry gives a tridiagonal matrix. With \(p=p_0+j\) and \(\rho_j=-j(j+\nu)/(2j+\nu)\) the ratio of the subleading to the leading coefficient in the polynomial, we obtain
\begin{align}
 (\Ax^{(\nu)})_{jj}
  &=-4p(p-1)+4(1+b)[(p-1)^2\rho_j-p^2\rho_{j+1}],\notag\\
 (\Ax^{(\nu)})_{j,j+1}
  &=\frac{4(1+b)p^2(j+1)(j+\nu+1)}
  {(2j+\nu+2)\sqrt{(2j+\nu+1)(2j+\nu+3)}} .
\end{align}
At \(\nu=2\) these entries reduce to \((2+6b)p(p-1)\) and \(2(1+b)p(p^2-1)/\sqrt{4p^2-1}\). The coefficient of \(b\) gives \(\Ap\), and \(\As=\Ap-4\operatorname{diag}[p(p-1)]\) gives the perturbation in eq.~\eqref{pert}.

Let \(D_j,T_j\) denote the diagonal and off-diagonal entries of \(\Ap\). With \(w_{-1}=0,w_0=1,T_{-1}=0\), form
\begin{equation}
 w_{j+1}=(z_*-D_j)w_j-T_{j-1}^2w_{j-1},\qquad
 V_j=\frac{w_j}{\prod_{i<j}T_i}\qquad (0\leq j<16)
\end{equation}
and put all remaining entries equal to zero. We choose the rational shift \(z_*\) by 160 bisections in \([8,12]\) using positivity of the leading minors of the 16-dimensional matrix minus \(z_*\). For the unit vector \(V/\|V\|\), the Rayleigh quotient \(\varrho\) and squared residual \(\epsilon^2\) are rational. The latter includes the first discarded row \(T_{15}^2|V_{15}|^2/\|V\|^2\). Using the lower bound 24 on the second planar eigenvalue, Temple's inequality gives
\begin{align}
 \varrho-\frac{\epsilon^2}{24-\varrho}\leq c^2\leq\varrho,\qquad
 \varrho&\simeq11.58766232682556,\quad \epsilon^2<2.71\times10^{-20},\notag\\
 3.404065558538&<c<3.404065558539 .
\end{align}
Choosing the sign of \(v_0\) for positive overlap and putting \(\eta_0=\epsilon/(24-\varrho)\), the spectral decomposition bounds the squared distance in the planar form norm by \(24\eta_0^2+\varrho\eta_0^4\). This uses the decrease of \(\lambda/(\lambda-\varrho)^2\) for \(\lambda\geq24\). Since \(\As\leq\Ap/2\), the error in the trial value \(d=2.29528721784756\) is less than \(\sqrt{\varrho(24\eta_0^2+\varrho\eta_0^4)}<2.3\times10^{-10}\). This bound does not apply to \(e_2\).

For \(j\geq J_{\max}\) in the massless case, \(a_j\geq2x(j+1)\). Set \(a_*=2x(J_{\max}+1)\) and \(q_*=\ee^{-2\pi x}[(J_{\max}+2)/(J_{\max}+1)]^2\). For \(q_*<1\) the two geometric sums give
\begin{equation}
 \sum_{j\geq J_{\max}}F(a_j)\leq
 \frac{\ee^{-\pi a_*}(a_*^2+2a_*/\pi+2/\pi^2)}
 {(1-\ee^{-2\pi a_*})(1-q_*)}.
\end{equation}
This estimates the omitted exact levels separately from the accuracy of the retained ones.

For a finite form projection let \(H_b=\As+b\Ap-1\) and \(U_b=\Tr\ee^{-\vartheta H_b}\). In the eigenbasis of \(H_b\) with eigenvalues \(\epsilon_i\), put \(P_{ij}=(\Ap)_{ij}\). Then
\begin{align}
 \partial_b U_b&=-\vartheta\sum_i P_{ii}\ee^{-\vartheta\epsilon_i},\notag\\
 \partial_b^2 U_b&=\vartheta^2\sum_{i,j}|P_{ij}|^2
     \int_0^1\ee^{-\vartheta[(1-v)\epsilon_i+v\epsilon_j]}\dd v .
\end{align}
Keeping the diagonal terms and applying Cauchy--Schwarz gives \(U_b\partial_b^2U_b\geq(\partial_bU_b)^2\). Since \(\ee^\vartheta K(\vartheta)\) is the integral of the positive spherical heat kernel between antipodes, H\"older's inequality preserves log-convexity under integration with \(K(\vartheta)/(2\vartheta)\). In the form limit, \(\partial_b^2\log\W(\sqrt b)\geq0\).

\subsection{Form domain and removal of the wall}\label{wall}

Here we complete the argument of section~\ref{staticsec} for the removal of the wall. For \(\phi=u^{p_0}h\), the lower form is \(4\int_0^1u^{\nu+1}(1-u)|\partial_u h|^2\dd u+4p_0(p_0-1)\|\phi\|^2\). For \(\nu>0\), integrating \((u^\nu)'|h|^2\) with a cutoff near zero and applying Cauchy--Schwarz bounds \(\int_0^{1/2}u^{\nu-1}|h|^2\dd u\) by a multiple of this form. This controls the additional kinetic term with coefficient \((1+b)(1-u)\) at fixed \(b>0\). The weighted radial kinetic term and the integral of \(|\phi|^2/u^3\) are therefore controlled in the form norm, so the domain is independent of \(b>0\) and \(\nu\geq1\), with the corresponding weighted polynomials as a core. By zero extension and form approximation the wall eigenvalues decrease to their limiting values. Equations~\eqref{odd} and~\eqref{bound} then justify removal of the wall by dominated convergence.

\subsection{Numerical evaluation}\label{numapp}

Here we give the details of the numerical methods of section~\ref{num}. For the heat-kernel evaluation we integrate eq.~\eqref{angular} with the spectrum of appendix~\ref{matrix}, using Poisson summation for \(\vartheta<1\),
\begin{equation}
 K(\vartheta)=\frac{\sqrt\pi}{\vartheta^{3/2}}\sum_{n=0}^\infty
 \left(\xi_n-\frac12\right)\ee^{-\xi_n},\qquad
 \xi_n=\frac{\pi^2(n+1/2)^2}{\vartheta}.
\end{equation}

The contour evaluation follows from eq.~\eqref{contour}. With \(v_q=\partial_s\log Y_q\), eq.~\eqref{source} gives
\begin{equation}
 f\partial_s v_q=q^2-1+(\nu^2-4)b\ee^{2s}
                 -(2f+\partial_s f)v_q-fv_q^2,\qquad
 \log\widehat G_\nu(q)=\int_0^\infty(v_q-v_1)\dd s .
 \label{riccati}
\end{equation}
For \(f=f_1s-2s^2+\cdots\), \(f_1=2+4b\), the regular solution \(v_q=v_{q,0}+v_{q,1}s+\cdots\) has
\begin{equation}
 v_{q,0}=\frac{q^2-1+(\nu^2-4)b}{f_1},\quad
 v_{q,1}=\frac{2(\nu^2-4)b-(2f_1-4)v_{q,0}-f_1v_{q,0}^2}{2f_1}.
\end{equation}
A zero of \(Y_q\) at finite radius would imply \(q^2=-a_j(r_{\rm w})^2\), excluded for \(\re q>0\). Equation~\eqref{riccati} therefore gives the continuous logarithm.

For table~\ref{tab:mass} we integrate from \(s=10^{-7}\) to \(\max(B,0)+18\) using DOP853 with relative and absolute tolerances \(4\times10^{-12}\) and \(6\times10^{-14}\), respectively. We take \(\delta=1/2\) and 24 Gauss--Legendre points per unit interval up to \(\omega=17\). As a separate check at \(m=0\) we integrate from \(s=10^{-8}\) with \(\delta=0.32,0.50,0.71\) and up to 28 points per interval. We use double precision for the radial equation and mass scan. For \(C(2)\) we also evaluate the log-gamma integrals to 42-digit working precision at \(\delta=1/2,3/2\).

For small \(x\) we solve eq.~\eqref{throat} on a cell-centred mesh ending at \(s=B+6\). We use the flux \(f_{i+1/2}(\Psi_{i+1}-\Psi_i)/h\), zero horizon flux and a Dirichlet condition at the outer face. We retain 55 levels, computed by bisection with absolute tolerance \(2\times10^{-12}\), and extrapolate with \([4\W(h/2)-\W(h)]/3\) at \(h=0.02\).

\subsection{Normalization on the BTZ quotient}\label{btz}

For the BTZ metric \(f=(r^2-r_h^2)/L^2\), \(J\) shifts the angle by \(\pi\) on a circle of period \(2\pi\). With \(u=r_h^2/r^2\) and \(\Delta_3=1+\sqrt{1+m^2L^2}\), the static problem gives
\begin{align}
 {\cal L}_3&=-4x^2u\partial_u[(1-u)\partial_u]+x^2m^2L^2/u,\notag\\
 \phi_j&=u^{\Delta_3/2}{}_2F_1(-j,j+\Delta_3;\Delta_3;u),\qquad
 a_{3j}=x(2j+\Delta_3) .
\end{align}
Here \({\cal L}_3\phi_j=a_{3j}^2\phi_j\). Summing over \(n\in\Z\) with parity \((-1)^n\) gives \(F_3'(a)=-\pi/\sinh(\pi a)\). Hence
\begin{equation}
 \W_3=-\sum_{j\geq0}\log\tanh\frac{\pi a_{3j}}{2}
 =2\sum_{\substack{l\geq1\\l\ {\rm odd}}}
 \frac{\ee^{-\pi xl\Delta_3}}{l(1-\ee^{-2\pi xl})}.
 \label{btzsum}
\end{equation}
The summand \(\ee^{-(\Delta_3-1)\pi xl}/[l\sinh(\pi xl)]\) agrees with the odd images in eq.~(47) of ref.~\cite{r7} with \(h=\Delta_3/2\) and nome \(\ee^{-2\pi x}\). This is twice the image term in \(\log Z_+\), as required by eq.~\eqref{pair}. Both sums give \(0.0903852751\) at \(x=1/2,\Delta_3=2\).

For \(x\to0\) the sum over \(j\) in eq.~\eqref{btzsum} becomes an integral. With \(t=\pi a_{3j}/2\) we find
\begin{equation}
 \W_3\simeq\frac1{\pi x}\int_0^\infty(-\log\tanh t)\,\dd t=\frac{\pi}{8x},
 \qquad x\to0 .
 \label{btzsmall}
\end{equation}
Thus the relative determinant of the BTZ quotient grows as a power of \(1/x\), in contrast to the logarithm in eq.~\eqref{offset}.

\section{Geometric response to the Gauss--Bonnet coupling}\label{gb}

This appendix contains a supplementary result. We determine the first-order response of the observable to the leading higher-curvature correction of the background. We consider the Einstein branch of the five-dimensional Gauss--Bonnet black hole~\cite{cai} with gravitational Lagrangian proportional to
\begin{equation}
 R+\frac{12}{L^2}+\frac{\GB L^2}{2}
 \left(R_{abcd}R^{abcd}-4R_{ab}R^{ab}+R^2\right).
\end{equation}
We isolate the metric response of a minimally coupled massless field by setting the coefficients of matter operators such as \(R\Phi^2\) and \(L^2R_{abcd}R^{abcd}\Phi^2\) to zero.

For \(g_{tt}=-N_*^2 f_{\rm GB}\), \(N_*^2=(1+\sqrt{1-4\GB})/2\) fixes the boundary speed of light. With \(h=L^2(f_{\rm GB}-1)/r^2\), the first integral \(r^4(1-h+\GB h^2)=L^4(b^2+b+\GB)\) gives
\begin{align}
 f_{\rm GB}&=\frac{2f_E}
 {1+2\GB u/b+\sqrt{1-4\GB+4\GB(1+1/b+\GB/b^2)u^2}},
 \notag\\
 T_H L&=\frac{N_* x(1+2b)}{2\pi(b+2\GB)} .
 \label{gbmetric}
\end{align}
Here \(f_E\) is given in eq.~\eqref{radial}. We require \(1-4\GB>0\), a real exterior root and \(1+2\GB/b>0\). The planar bounds \(-7/36\leq\GB\leq9/100\)~\cite{brig,bm} do not ensure spherical stability. The lapse enters only through \(T_H\).

Expanding \(f_{\rm GB}/b=(1/u-u)[1+\GB(1-u^2)+O(\GB^2)]+O(b^{-1})\), we find for the lowest planar eigenvalue \(c_{\rm GB}^2\) and the screening mass
\begin{align}
 c_{\rm GB}^2&=c^2+\GB\,g_{\rm P}+O(\GB^2),\qquad
 g_{\rm P}=4\int_0^1(1/u-u)(1-u^2)|\partial_u v_0|^2\dd u
 =8.86351,\\
 \frac{\scrm(\GB)}{\pi T_H}&=\frac{c_{\rm GB}}{N_*}
 =c[1+\kappa_{\rm GB}\GB+O(\GB^2)],\qquad
 \kappa_{\rm GB}=\frac12+\frac{g_{\rm P}}{2c^2}=0.882455 .
 \label{gbplanar}
\end{align}
Finazzo and Noronha~\cite{fn} studied the planar axion screening mass numerically. Using eq.~\eqref{gbplanar} in the prefactor and exponent of eq.~\eqref{overviewT} gives
\begin{equation}
 \left.\partial_{\GB}\log\W\right|_{T_H,0}
 =-\kappa_{\rm GB}(\pi c\thh-2)+O(\thh^{-1}).
\end{equation}
Subtracting the leading expression from the full derivative gives \(-1.887\), \(-0.946\) and \(-0.475\) at \(x=10,20,40\), respectively.

For the spherical black hole, differentiating eq.~\eqref{gbmetric} gives
\begin{align}
 \left.\partial_{\GB}\log f_{\rm GB}\right|_{x,0}
 &=1-u/b-(1+1/b)u^2,\qquad
 \partial_x\log f_E=\frac{2x}{b+u/(1+u)},\notag\\
 x'_T\equiv\left.\partial_{\GB}x\right|_{T_H,0}
 &=\frac{x(1+2b)}{2b-1}\left(\frac12+\frac2b\right).
 \label{gbshift}
\end{align}
Applying the Hellmann--Feynman relation to eq.~\eqref{radial}, we obtain for either variation
\begin{equation}
 \partial\lambda_j=4\int_0^1(\partial f_{\rm GB})|\partial_u\phi_j|^2\dd u,\qquad
 \partial\W=-\frac\pi4\sum_j\frac{a_j\,\partial\lambda_j}{\sinh(\pi a_j)} .
 \label{gbhf}
\end{equation}
At fixed \(x\) and zero coupling, \(-2/b\leq\partial_{\GB}\log f_{\rm GB}\leq1\). At fixed \(T_H\) we add \(x'_T\partial_x\log f_E\), with \(\partial_x\log f_E\geq2x/(b+1/2)\). The total derivative is at least \(-2/b+(2b+8)/(2b-1)>0\) for \(b>1/2\) and at most \((4b+7)/(2b-1)<0\) for \(b<1/2\). Equation~\eqref{gbhf} gives the opposite signs for \(\partial_{\GB}\W\).

\begin{figure}[!htb]\centering
\paperfigure{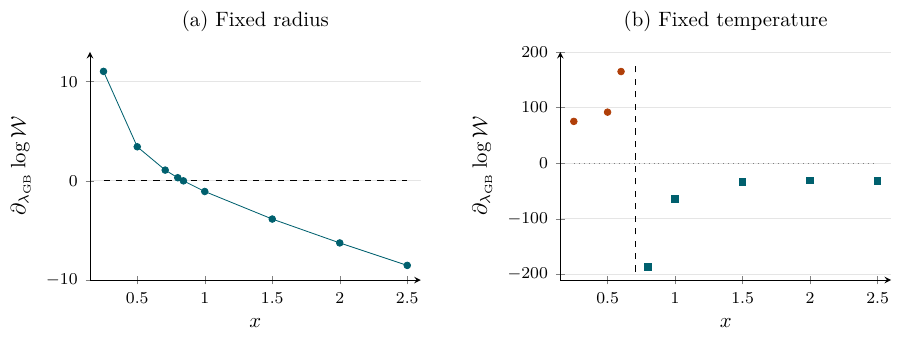}
\caption{Massless \(\partial_{\GB}\log\W\) at \(\GB=0\). (a) At fixed \(x\) the derivative vanishes near \(x=0.842\). (b) At fixed \(T_H\) the small (circles) and large (squares) branches have opposite signs. The vertical line marks \(x=1/\sqrt2\), where the derivative is undefined.}\label{fig:curvature}
\end{figure}

The fixed-radius response changes sign near \(x=0.842\) (figure~\ref{fig:curvature}). At \(x=0.5\) the horizon shift raises the derivative from \(3.438\) to \(91.777\). Richardson extrapolation of symmetric differences at \(10^{-5}\) and \(5\times10^{-6}\) confirms the fixed-temperature slopes to relative accuracy \(10^{-6}\) at eight radii in \([0.25,5]\). The expansion is nonuniform near \(2b=1\) or for large \(|\GB|/b\).

\end{document}